\documentclass[11pt]{article}
\usepackage[margin=1in]{geometry}
\usepackage{amsmath,amssymb,amsthm,mathtools}
\usepackage{booktabs}
\usepackage[dvipsnames]{xcolor}
\usepackage[numbers,sort&compress]{natbib}
\usepackage[colorlinks=true,linkcolor=blue!50!black,citecolor=blue!50!black,urlcolor=blue!50!black]{hyperref}
\usepackage[capitalise,nameinlink]{cleveref}
\usepackage{enumitem}
\usepackage{tikz}

\definecolor{magic}{HTML}{D85A30}\definecolor{magicbg}{HTML}{FAECE7}\definecolor{helper}{HTML}{0F6E56}\definecolor{helperbg}{HTML}{E1F5EE}

\newtheorem{theorem}{Theorem}
\newtheorem{lemma}{Lemma}
\newtheorem{proposition}{Proposition}
\newtheorem{corollary}{Corollary}

\theoremstyle{definition}
\newtheorem*{definition}{Definition}
\newtheorem{remark}{Remark}
\crefname{section}{Sec.}{Secs.}\crefname{appendix}{App.}{Apps.}\crefname{supsec}{Sec.}{Secs.}
\newif\ifn \nfalse
\newcommand{\methodsref}{\ifn Methods\else\cref{app:proofs}\fi}
\newcommand{\msub}[1]{\ifn\subsection*{#1}\else\subsection{#1}\fi}

\newcommand{\Tr}{\operatorname{tr}}
\newcommand{\ket}[1]{|#1\rangle}
\newcommand{\bra}[1]{\langle #1|}
\newcommand{\proj}[1]{|#1\rangle\langle #1|}
\newcommand{\Id}{\mathbb{I}}
\newcommand{\cC}{\mathcal{C}}

\newcommand{\cK}{\mathcal{K}}
\newcommand{\cW}{\mathcal{W}}
\newcommand{\cU}{\mathcal{U}}
\newcommand{\rs}{\rho_\star}

\newcommand{\Ou}{\mathsf{O}}

\title{Contextuality suffices for quantum computation\\ with noncontextual ancillas}
\author{Shiroman Prakash\\[2pt]{\small Department of Physics and Computer Science, Dayalbagh Educational Institute, Agra 282005, India}}
\date{December 2026}

\begin{document}
\maketitle

\begin{abstract}
What makes a quantum computer more powerful than a classical one? Contextuality -- the incompatibility of quantum mechanics with certain hidden-variable theories -- is a leading candidate. For qudits of odd prime dimension, Howard et al.\ showed that contextuality with respect to stabilizer measurements is necessary for universal quantum computation with magic states. Whether it is also sufficient has been questioned, because some contextual states cannot be distilled into magic states by stabilizer operations alone. However, the classical simulation behind this necessity also covers the preparation of noncontextual states, so these should also be free for a question about the origin of computational power. Here we show that, with these free preparations, contextuality is sufficient. Stabilizer operations with two-qudit noncontextual ancillas remain efficiently simulable, yet copies of any contextual state added to them give universal quantum computation. Teleportation through these ancillas implements maps that isolate the violation of a noncontextuality inequality, amplify it and convert it into a magic state. In the conventional magic state model the protocols activate bound magic, the undistillable contextual states mentioned above. If quantum computers cannot be simulated efficiently, then with noncontextual operations, contextuality is precisely what separates classically simulable from universal quantum computation.
\end{abstract}

\section{Introduction}
Why are quantum computers more powerful than classical ones? Many properties of quantum states have been identified as necessary for a computational advantage, but a property that is necessary need not be sufficient. Entanglement is the classic example. An exponential speed-up in pure-state quantum computation requires entanglement among a growing number of parties~\cite{JL}, yet a class of circuits that create highly entangled states (Clifford gates and Pauli measurements) can be simulated efficiently on a classical computer~\cite{Gottesman}. In the magic state model~\cite{BK} these simulable operations become universal when supplied with suitable non-stabilizer states. Magic, that is, being a non-stabilizer state, is again necessary but not sufficient, since some mixed non-stabilizer qudit states still allow an efficient classical simulation~\cite{VFGE}. Is there a property that is both necessary and sufficient?

Contextuality is a natural candidate. Whether quantum mechanics can be completed by hidden variables was debated from its early days~\cite{EPR,Bohr35}. Bell and, independently, Kochen and Specker showed that no hidden-variable model reproduces quantum mechanics if each measurement has a predetermined outcome, independent of which compatible measurements are performed along with it~\cite{Bell66,KS67}. This failure is contextuality, and it generalizes the nonlocality of entangled states. For qudits of odd prime dimension $d$, contextuality with respect to stabilizer measurements coincides with negativity of the Wigner function, a quasi-probability distribution over phase space~\cite{HWVE,Delfosse}, and it is necessary for universal quantum computation in the magic state model~\cite{VFGE,ME}. Howard et al.\ therefore suggested that contextuality might also be sufficient~\cite{HWVE}.

In the stabilizer model, sufficiency would require that every contextual state can be distilled, that is, converted by stabilizer operations on many copies into nearly pure non-stabilizer states. This is untrue. Some contextual states cannot be distilled by any code of bounded length~\cite{PG}, as for qubits~\cite{CB10}, and very recently contextual states were found that no stabilizer protocol distills at all, in every odd prime dimension~\cite{dSZ} (see also~\cite{Luo}), again following qubit examples~\cite{KEK}. It is tempting, therefore, to conclude that contextuality is \textit{not}, in fact, the resource behind quantum computational advantage.

However, the same puzzle arose for entanglement, and it has a satisfying answer. Being entangled is not the same as violating a Bell inequality, since some entangled states admit a local hidden-variable model~\cite{Werner89}, and some entangled states cannot be distilled into pure entanglement at all~\cite{HHH98}. Yet every entangled state of two parties is a resource for nonlocality when it is combined with a suitable ancilla state that, while possibly entangled, does not violate the CHSH inequality by itself~\cite{MLD08}. Hence, with such ancillas, being entangled and being a resource for nonlocality coincide.

Which operations should be free in the setting of computation? Classical simulability determines the answer. The simulation behind the necessity of contextuality~\cite{VFGE,ME} applies to every noncontextual input, not only to stabilizer states. Some noncontextual states lie outside the convex hull of the stabilizer states, so magic, the departure from that hull, was already known to be distinct from contextuality~\cite{VFGE}. It therefore covers stabilizer operations together with the preparation of noncontextual states, and these \emph{noncontextual operations} are the free operations of any model that takes noncontextuality as its notion of classical behavior. They remain classically simulable, and contextuality remains necessary. Can every contextual state then promote them to universal quantum computation?

Here, we show that they can. Contextuality is not only necessary~\cite{HWVE,SDSP} but also sufficient. With noncontextual operations, every contextual state of any number of qudits, in any odd prime dimension, is universal for quantum computation, and noncontextual ancillas on at most two qudits suffice (\cref{thm:universal}). The answer is analogous to the one for entanglement~\cite{MLD08}.

The argument has two steps. First, teleportation through a noncontextual ancilla implements every map whose Choi state -- the output of the map on half of a maximally entangled pair -- is noncontextual (\cref{lem:teleport}). Second, three circuits of such maps -- a pair reduction, an amplifier and a transducer -- isolate the violation of a noncontextuality inequality of Howard et al.~\cite{HWVE}, amplify it and convert it into a magic state that injects a non-Clifford gate (\cref{fig:protocols}). Noncontextual operations cannot create a violation. They can, however, strengthen one by consuming many copies of the state. We design the circuits with the intuition of electrical networks~\cite{SE71,S77,SSS11,SSS17}, in which a Wigner function is a distribution of weight over operating points. Each circuit is built from single-qudit noncontextual maps, which can be implemented by teleportation through two-qudit noncontextual ancillas.

For a single qutrit, the smallest system that can be contextual in the Kochen--Specker sense~\cite{KS67,KCBS}, single-qutrit ancillas already suffice (\cref{prop:activation,cor:onefree}).

The protocols also say something about the stabilizer model, where only stabilizer operations are free. There, some contextual states cannot be distilled, and we call them bound magic, by analogy with bound entangled states, which cannot be distilled into pure entanglement~\cite{HHH98}. The combination of a bound magic state and a noncontextual ancilla, itself undistillable, becomes distillable, much as bound entanglement can be activated~\cite{VW}. Bound magic states thus sharpen the distinction between magic and contextuality, since they cannot be distilled with stabilizer operations alone, yet are universal with noncontextual operations. Hence, in every odd prime dimension, the undistillable states form neither a convex set nor one closed under tensor products. Some cost is unavoidable: the number of copies needed diverges as a noisy contextual state approaches the noncontextual states (\cref{cor:limits,cor:noisy}).

\section{Noncontextual operations}

Let us first fix notation. Throughout, $d$ is an odd prime, and a register of $n$ qudits has dimension $D=d^n$ and phase space $\mathbb Z_d^{2n}$. To each phase point $v=(z,x)$ assign the Weyl operator $T_v$, a generalized Pauli operator with $T_{(z,x)}\ket j=\omega^{z\cdot(j+x/2)}\ket{j+x}$, where $\omega=e^{2\pi i/d}$ and division by $2$ is modulo $d$, and the phase-point operator $A_v=T_vA_0T_v^\dagger$, a Hermitian unitary with $A_0\ket j=\ket{-j}$ at the origin. We call the origin the \emph{dead point}, for a reason explained below. Conjugation by a Weyl operator translates phase space, $T_uA_vT_u^\dagger=A_{u+v}$. The Wigner function $W_\rho(v)=D^{-1}\Tr(A_v\rho)$ of a state $\rho$ is a quasi-probability distribution on phase space: it sums to one but some of its entries can be negative~\cite{Gross}. Full conventions are collected in \methodsref.

A \emph{stabilizer protocol} uses Clifford unitaries, stabilizer ancillas, Pauli measurements with feed-forward, discarding, and postselection on outcomes. For qutrits we use the depolarized Strange states~\cite{vDH,VMGE}
\begin{equation}\label{eq:strangeline}
\rho_\epsilon=(1-\epsilon)\proj S+\epsilon\,\Id/3,\qquad \ket S=(\ket1-\ket2)/\sqrt2 .
\end{equation}
The Wigner function of $\rho_\epsilon$ is $\tfrac49(\epsilon-\tfrac34)$ at the origin and positive elsewhere, so $\rho_\epsilon$ is Wigner-negative for $\epsilon<3/4$.

A Wigner-positive state admits a noncontextual hidden-variable model for stabilizer measurements, and a Wigner-negative state does not~\cite{HWVE,Delfosse}. We therefore call the stabilizer operations together with the preparation of any Wigner-positive state of at most two qudits the \emph{noncontextual operations}, and the states so prepared \emph{noncontextual ancillas}, or simply ancillas. The noncontextual operations contain the usual stabilizer operations, since stabilizer states are Wigner-positive. A circuit of noncontextual operations, with measurements and classical feed-forward, can be simulated efficiently on a classical computer, and so can postselection on events whose probability is bounded below by an inverse polynomial. Any fixed bound on the size of the noncontextual ancillas would keep the simulation efficient; our protocols need only two-qudit ancillas.

The simulation (\methodsref) samples a phase point from the Wigner functions of the prepared states and propagates it through the circuit~\cite{VFGE,ME}. It is a noncontextual hidden-variable model, and in odd dimension it is the only one for stabilizer operations. Schmid et al.\ showed that every noncontextual model of stabilizer states, measurements and Clifford gates, in the generalized sense of Spekkens~\cite{Spekkens05,Spekkens08}, is given by Gross's Wigner function~\cite{SDSP}. Apart from the bound on their size, the noncontextual operations are therefore determined by the stabilizer operations and the requirement of noncontextuality. 

We call a state $\rho$ \emph{universal} if noncontextual operations on copies of $\rho$ implement, to any desired accuracy, a gate set that is universal for quantum computation, acting directly on the qudits. Such a state is necessarily contextual, even if ancillas of any size are allowed. Indeed, stabilizer operations on copies of a noncontextual state and on Wigner-positive ancillas, postselection included, implement only maps with Wigner-positive Choi states (\cref{lem:teleport}), and such maps stay a fixed distance away from every non-Clifford gate (\cref{prop:necessity} in \methodsref).

\emph{Wigner kernels.} Since $\rho=\sum_uW_\rho(u)A_u$, a completely positive map $\mathcal L$ acts on Wigner functions by a kernel,
\begin{equation}\label{eq:kernel}
W_{\mathcal L(\rho)}(y)=\sum_uK_{\mathcal L}(y|u)\,W_\rho(u),\qquad K_{\mathcal L}(y|u)=W_{\mathcal L(A_u)}(y).
\end{equation}
We call $\mathcal L$ \emph{Wigner-positive} if $K_{\mathcal L}\ge0$. Such channels are called completely positive Wigner-preserving in~\cite{WWS19}. Stabilizer operations, with or without postselection, are Wigner-positive~\cite{VFGE,ME}.

The first observation is that a Wigner-positive map $\mathcal L$ can be wired in through its Choi operator $J_{\mathcal L}=(\mathrm{id}\otimes\mathcal L)(\proj\Phi)$, the output of $\mathcal L$ on half of the maximally entangled state $\ket\Phi=D^{-1/2}\sum_j\ket{jj}$. The following lemma combines three known facts: the characterization of Wigner-positive channels by their Choi states~\cite{WWS19}, the Choi reconstruction formula~\cite{Watrous}, and teleportation of an operation through a resource state~\cite{GC99}.

\begin{lemma}[Teleportation]\label{lem:teleport}
Every nonzero Wigner-positive completely positive map $\mathcal L$ can be applied, with postselection, by stabilizer operations on one copy of the Wigner-positive state $J_{\mathcal L}/\Tr J_{\mathcal L}$, and conversely every postselected stabilizer operation on Wigner-positive ancillas is a Wigner-positive map.
\end{lemma}

Once Wigner-positive states of any size are allowed, the noncontextual operations are therefore the completely positive maps with nonnegative Wigner kernel, applied with postselection. Our model keeps only ancillas on at most two qudits. Can such operations still make every contextual state universal?

\section{Amplifying a noncontextuality inequality}\label{sec:circuits}
\begin{figure}[tbp]
\centering
\includegraphics[width=\textwidth]{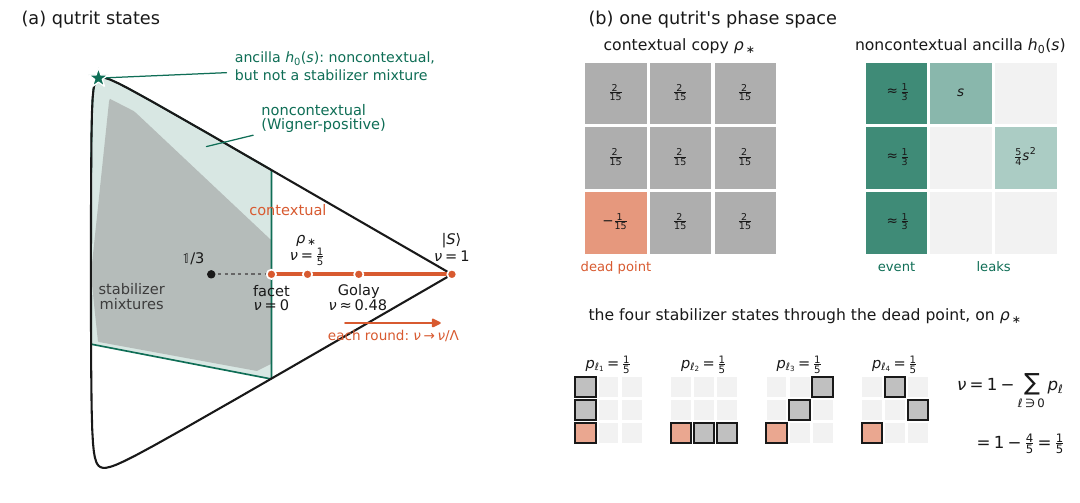}
\caption{Qutrit state space. (a) The plane of qutrit states through $\Id/3$, the Strange state $\ket S$ and the ancilla $h_0(s)$ of \cref{prop:activation} at $s=1/25$. The stabilizer mixtures (gray) lie inside the Wigner-positive, that is noncontextual, states (green), and both meet the Strange line (orange) at the facet $\nu=0$. Marked on the line are $\rs=(2\Id-A_0)/5$ with $\nu=1/5$, the Golay threshold at $\nu\approx0.48$, and $\ket S$ with $\nu=1$. The ancilla is noncontextual but not a mixture of stabilizer states. (b) The phase space $\mathbb Z_3^2$ of one qutrit, with $x$ horizontal and the dead point at the bottom left. Top: the Wigner functions of $\rs$, negative only at the dead point, and of $h_0(s)$, whose small leaks are exaggerated. Bottom: the four stabilizer states whose lines pass through the dead point; $\nu$ is one minus their total probability.}
\label{fig:phasespace}
\end{figure}

Circuits of noncontextual parts raise contextuality by acting on the violation of the noncontextuality inequality that Howard et al.\ attach to each phase point~\cite{HWVE}. It bounds a sum of probabilities of stabilizer measurement outcomes on $\rho$ and a second qudit. At the dead point, every noncontextual model obeys the bound $d^3$, while a qudit state $\rho$ attains the value $d^3+\nu$~\cite[Eqs.~(13)--(15) and Thm.~1]{HWVE}, with
\begin{equation}\label{eq:violation}
\nu=-d\,W_\rho(0)=-\Tr(A_0\rho).
\end{equation}
So $\nu$ is the violation of the inequality, and it is positive exactly when $W_\rho(0)<0$.  The $d+1$ stabilizer states whose Wigner functions are uniform on the lines $\ell$ in $\mathbb Z_d^2$ through the dead point have projectors $\Pi_\ell$ that sum to $\Id+A_0$, so $\nu=1-\sum_{\ell\ni0}\Tr(\Pi_\ell\rho)$ (\cref{fig:phasespace}(b)).

The violation depends on $\rho$ only through one two-outcome measurement. Let $P_\pm=(\Id\pm A_0)/2$ be projectors of rank $m_\pm=(d\pm1)/2$. Then $\nu=\Tr(P_-\rho)-\Tr(P_+\rho)$ is the difference between the two outcome probabilities of the \emph{parity measurement} $\{P_-,P_+\}$. The states that carry only this information form the \emph{parity line}
\begin{equation}\label{eq:parityline}
\rho_\alpha=\alpha\,\frac{P_-}{m_-}+(1-\alpha)\,\frac{P_+}{m_+},\qquad \nu=2\alpha-1 .
\end{equation}
Averaging any qudit state over the Cliffords that fix the origin, a \emph{twirl}, moves it onto the parity line without changing $\nu$, since these Cliffords fix $A_0$ and permute the other phase points transitively. The state $\rho_\alpha$ is Wigner-negative when $\alpha>1/2$, and $\alpha=1/2$ lies on the facet $W(0)=0$ of the Wigner-positive states. For $d=3$ one has $P_-=\proj S$, and the parity line is the depolarized Strange line~\eqref{eq:strangeline}, with $\alpha=1-2\epsilon/3$.

We design the circuits with the intuition of electrical networks (\cref{fig:network} and \cref{sup:networks}). A phase point $u=(z,x)$ can be viewed as the operating point of a port, with $z$ the current through it and $x$ the voltage across it. The dead point is the operating point where both vanish. A Wigner function is then a distribution of weight over operating points, and contextuality is negative weight. Wigner-positive maps move weight with nonnegative coefficients~\eqref{eq:kernel}, so negative weight enters only with contextual input.

To keep the ancillas small, every circuit is built from Wigner-positive single-qudit maps, each applied through a two-qudit ancilla (\cref{lem:teleport}). Two such maps are combined by a stabilizer \emph{junction}, which applies $\mathrm{CSUM}^\dagger$ to two qudits, measures the second and keeps outcome $0$. On Wigner functions it pairs phase points with the same $x$ and adds their $z$ (\methodsref). In the network picture it therefore connects two ports in parallel: they share their voltage and add their currents. The output can reach the dead point only from pairs of input points $(t,0)$ and $(-t,0)$, that is, from equal and opposite currents at zero voltage.

A noncontextual operation cannot create negative weight, but it can concentrate it. We call a noncontextual map from several qudits to one a \emph{filter} if its output reaches the dead point only through an input at the dead point. In the network picture, its output port is dead only when an input port is dead. Before normalization, the weight of the output at the dead point is then $g\,W(0)$, where $W(0)$ is the dead-point weight of an input and the gain $g\ge0$ may depend on all the inputs (exactly, or at leading order in a small parameter of the ancillas). A filter therefore passes the violation~\eqref{eq:violation} of its inputs to its output. Postselection on success, which has probability $p$, divides all weights by $p$, and hence
\begin{equation}\label{eq:amplify}
\nu'=\frac\nu\Lambda,\qquad \Lambda=\frac pg .
\end{equation}
We call $\Lambda$ the normalized success probability. Whenever $\Lambda<1$, the output violates the inequality more strongly than the input. Contextuality is therefore amplified.

All the circuits below are filters, designed by three rules stated in \methodsref. The network picture suggests the circuits but plays no role in the proofs, which are finite computations with explicit Wigner kernels and are checked in the ancillary files.

\section{Universality with two-qudit ancillas}
\begin{theorem}[Contextuality is sufficient for universality]\label{thm:universal}
Let $d$ be an odd prime. Every contextual, that is Wigner-negative, state of any number of qudits is universal with two-qudit noncontextual ancillas. Conversely, no noncontextual state is universal, even with Wigner-positive ancillas of any size.
\end{theorem}

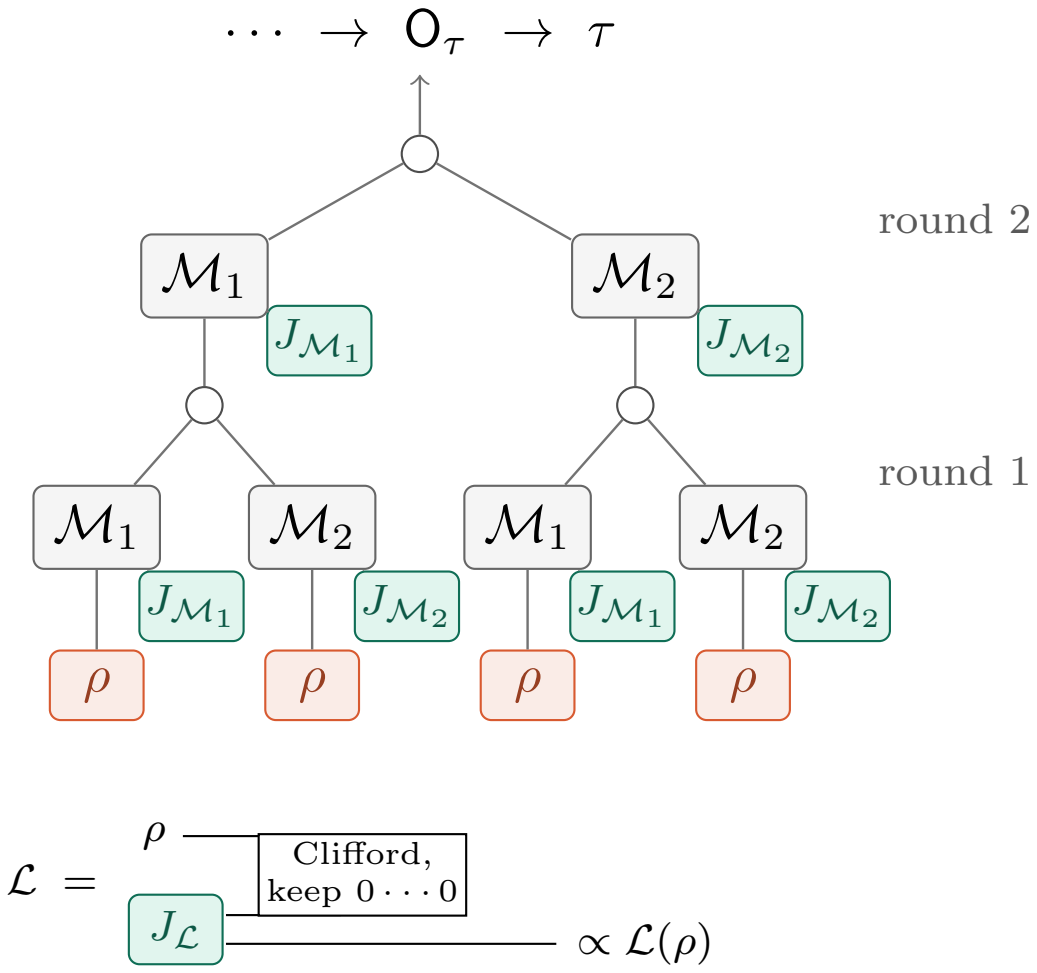
\begin{figure}[tbp]
\centering
\begin{tikzpicture}[x=0.95cm,y=0.95cm,
  lf/.style={draw,rounded corners=2pt,minimum width=0.62cm,minimum height=0.46cm,inner sep=1pt,font=\small},
  rr/.style={lf,draw=magic,fill=magicbg,text=magic!70!black},
  hh/.style={lf,draw=helper,fill=helperbg,text=helper!80!black,font=\scriptsize},
  gt/.style={draw=black!60,fill=black!4,rounded corners=2pt,minimum width=0.62cm,minimum height=0.5cm,font=\small},
  jn/.style={circle,draw=black!70,fill=white,inner sep=0pt,minimum size=0.24cm},
  ed/.style={black!55,line width=0.45pt}]
\foreach \i/\m in {0/1,1/2,2/1,3/2} {
  \node[rr] (R\i) at ({1.5*\i},0) {$\rho$};
  \node[gt] (M\i) at ({1.5*\i},1.1) {$\mathcal M_\m$};
  \node[hh] (J\i) at ({1.5*\i+0.66},0.55) {$J_{\mathcal M_\m}$};
  \draw[ed] (R\i)--(M\i); \draw[ed] (J\i)--(M\i);}
\node[jn] (X0) at (0.75,1.95) {}; \node[jn] (X1) at (3.75,1.95) {};
\draw[ed] (M0)--(X0); \draw[ed] (M1)--(X0); \draw[ed] (M2)--(X1); \draw[ed] (M3)--(X1);
\node[gt] (N0) at (0.75,2.85) {$\mathcal M_1$}; \node[gt] (N1) at (3.75,2.85) {$\mathcal M_2$};
\node[hh] (K0) at (1.55,2.4) {$J_{\mathcal M_1}$}; \node[hh] (K1) at (4.55,2.4) {$J_{\mathcal M_2}$};
\draw[ed] (X0)--(N0); \draw[ed] (X1)--(N1); \draw[ed] (K0)--(N0); \draw[ed] (K1)--(N1);
\node[jn] (X2) at (2.25,3.7) {};
\draw[ed] (N0)--(X2); \draw[ed] (N1)--(X2);
\node[font=\small] (O) at (2.25,4.55) {$\cdots\ \to\ \Ou_\tau\ \to\ \tau$};
\draw[ed,->] (X2)--(O);
\node[font=\scriptsize,text=black!65,anchor=west] at (5.3,1.5) {round 1};
\node[font=\scriptsize,text=black!65,anchor=west] at (5.3,3.25) {round 2};
\begin{scope}[shift={(0.1,-1.35)},font=\scriptsize]
\node[anchor=east] at (0.05,0) {$\mathcal L\;=$};
\node at (0.3,0.3) {$\rho$}; \node[hh] (JL) at (0.45,-0.35) {$J_{\mathcal L}$};
\draw (0.5,0.3)--(1.6,0.3); \draw (0.8,-0.25)--(1.6,-0.25); \draw (0.8,-0.45)--(3.1,-0.45);
\node[draw,fill=white,inner sep=1.5pt,align=center,font=\tiny] at (1.75,0.03) {Clifford,\\ keep $0\cdots0$};
\node[anchor=west] at (3.1,-0.45) {$\propto\mathcal L(\rho)$};
\end{scope}
\end{tikzpicture}
\caption{The protocol of \cref{thm:universal} for a single-qudit input. Contextual inputs are orange, noncontextual ancillas green, and circles are junctions. In each round of the amplifier, two copies pass through $\mathcal M_1$ and $\mathcal M_2$ and are joined by a junction, so the violation $\nu$ grows~\eqref{eq:amplify2}. Two rounds are shown. The transducer $\Ou_\tau$ then converts the result into the target $\tau$, for example a magic state. Inputs on $n>1$ qudits are first reduced to one qudit by pair reductions (not shown). Inset: each map $\mathcal L$ is applied by teleportation through its Choi state $J_{\mathcal L}$ (\cref{lem:teleport}).}
\label{fig:protocols}
\end{figure}

The proof is an explicit protocol consisting of four steps (\cref{fig:protocols}). Each step uses Wigner-positive single-qudit maps joined by junctions, whose closed forms are collected in \cref{lem:twoport} in \methodsref.

First, a Weyl operator moves a phase point $u_0$ where $W_\rho$ is negative to the dead point. Second, the \emph{pair reduction} merges two qudits into one, such that the output reaches the dead point only when both inputs are at the dead point, that is, the output port is dead only when both input ports are. The negative weight therefore survives, and for a state of $n$ qudits, $n-1$ applications leave a single qudit with $W(0)<0$, that is, with violation $\nu>0$.

Third, the \emph{amplifier} strengthens the violation. It applies a map $\mathcal M_1$ to one copy of this qudit and a map $\mathcal M_2$ to another, and joins the two. The kernel of the result at the dead point is
\[
K(0|u_1,u_2)=\tfrac{d^2-1}d\bigl([u_1=0]+[u_2=0]+(d-1)[u_1=u_2=0]\bigr)
\]
(\cref{lem:twoport}(b)), where $[\cdot]$ is $1$ if the condition holds and $0$ otherwise. The output therefore reaches the dead point only when at least one input is at the dead point, that is, the output port is dead only when one of the two branches is. The amplifier is therefore a filter, and its output has violation
\begin{equation}\label{eq:amplify2}
\frac{1+\nu'}{1-\nu'}=\Bigl(\frac{d+\nu}{d(1-\nu)}\Bigr)^{2},\qquad
\nu'=\frac{(d+1)\,\nu\,\bigl(2d-(d-1)\nu\bigr)}{(d^2+1)\nu^2-2d(d-1)\nu+2d^2}.
\end{equation}
This exceeds $\nu$ for $0<\nu<1$, has slope $(d+1)/d$ at the facet $\nu=0$ and the fixed point $\nu=1$. Repeated rounds therefore drive the violation to one.

Finally, the \emph{transducer} turns a qudit with violation close to one into a chosen state $\tau$ of $m$ qudits. It is the map
\[
\Ou_\tau(X)=\Tr(P_-X)\,\tau+\Tr(P_+X)\,\Id_{d^m},
\]
which prepares $\tau$ on the outcome $P_-$ of the parity measurement and the maximally mixed state on the outcome $P_+$. Its kernel is nonnegative because $|W_\tau|\le d^{-m}=W_{\Id}$. For a qudit with violation $\nu$ its normalized output is $\bigl((1+\nu)\tau+(1-\nu)\Id\bigr)/\bigl((1+\nu)+(1-\nu)d^m\bigr)$, which tends to $\tau$ as $\nu\to1$. The amplifier and the transducer depend on a qudit only through the parity probabilities $\Tr(P_\pm X)=(1\mp\nu)/2$, so no twirl is needed between rounds.

Aimed at the magic state $\ket{M_0}$ of a diagonal non-Clifford gate $M$~\cite{HV,CAB}, the transducer prepares copies of $\ket{M_0}$ to any accuracy. Each copy applies the non-Clifford gate $M^\dagger$ by a deterministic stabilizer operation~\cite[Thm.~5]{CAB}, and Clifford gates together with any non-Clifford gate are universal in prime dimension~\cite[App.~D]{CAB}. Every Wigner-positive map in the protocol acts on one qudit, so by \cref{lem:teleport} all ancillas are two-qudit states, and the number of copies is polynomial (\cref{rem:cost2}). The converse is \cref{prop:necessity}.

The ancillas do not depend on $\rho$. For each $d$, four fixed two-qudit noncontextual states -- the normalized Choi states of the pair reduction, the two amplifier maps and the transducer aimed at $\ket{M_0}$ -- already make every contextual state universal. The output need not be a magic state. Aimed at any state $\tau$ of $m$ qudits, the transducer prepares $\tau$ to any accuracy, with an $(m+1)$-qudit ancilla.

\section{Single-qutrit ancillas}
\Cref{thm:universal} uses two-qudit ancillas. Do single-qudit ancillas, applied directly by stabilizer operations, suffice? For a single qutrit they do, and the noncontextual ancillas can be taken as close to stabilizer states as we like (\cref{fig:phasespace}(a)). The activation of bound magic below therefore needs only ancillas arbitrarily close to stabilizer states. 

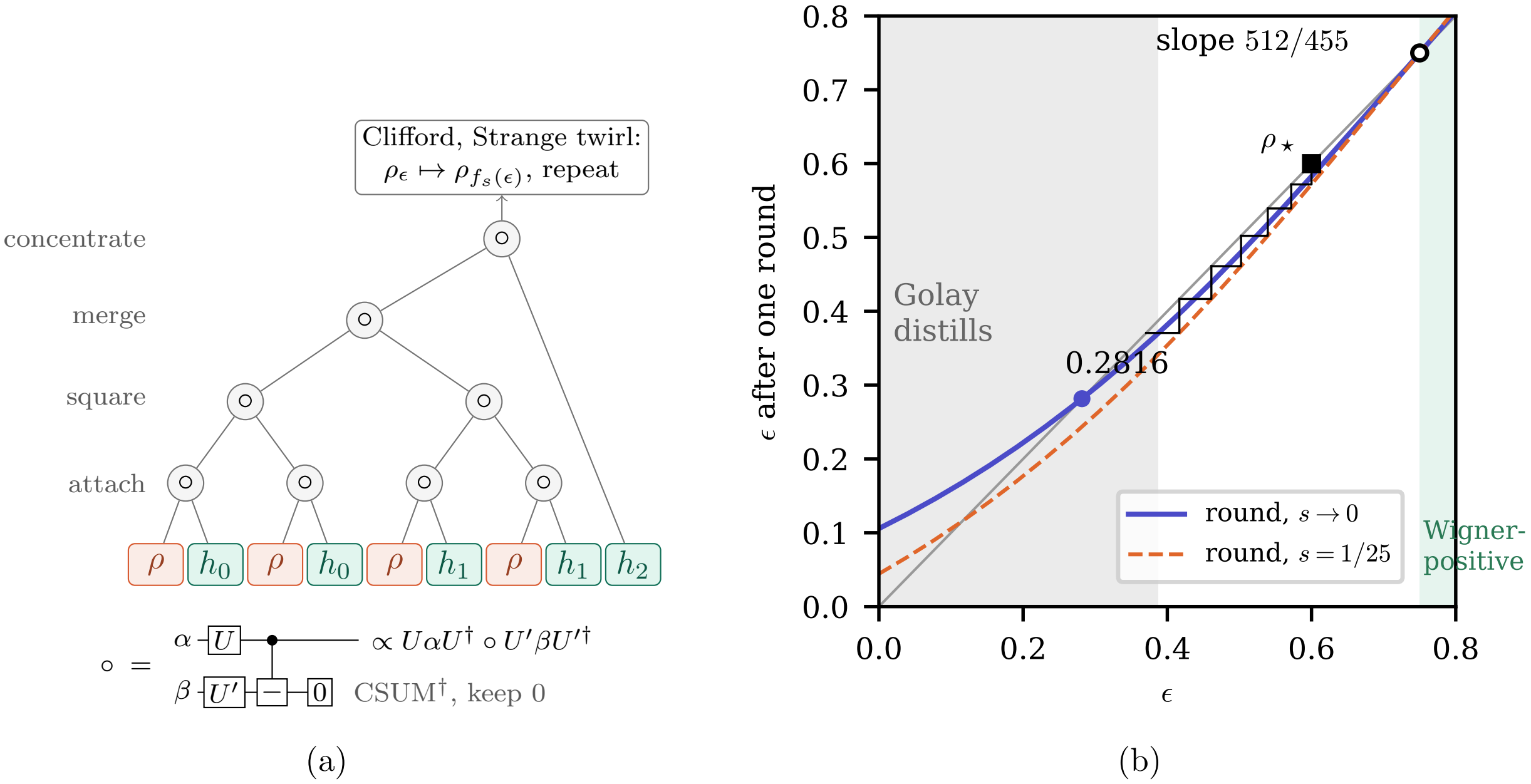
\begin{figure}[tbp]
\centering
\begin{minipage}[b]{0.46\textwidth}\centering
\begin{tikzpicture}[x=0.63cm,y=0.86cm,
  lf/.style={draw,rounded corners=2pt,minimum width=0.58cm,minimum height=0.44cm,inner sep=0pt,font=\small},
  rr/.style={lf,draw=magic,fill=magicbg,text=magic!70!black},
  hh/.style={lf,draw=helper,fill=helperbg,text=helper!80!black},
  gd/.style={circle,draw=black!55,fill=black!4,inner sep=0pt,minimum size=0.38cm,font=\small},
  ed/.style={black!55,line width=0.4pt}]
\foreach \i/\t/\st in {0/\rho/rr,1/h_0/hh,2/\rho/rr,3/h_0/hh,4/\rho/rr,5/h_1/hh,6/\rho/rr,7/h_1/hh,8/h_2/hh}
  \node[\st] (L\i) at (\i,0) {$\t$};
\foreach \j in {0,1,2,3} \node[gd] (A\j) at ({2*\j+0.5},1.0) {$\circ$};
\node[gd] (S0) at (1.5,2.0) {$\circ$}; \node[gd] (S1) at (5.5,2.0) {$\circ$};
\node[gd] (M) at (3.5,3.0) {$\circ$}; \node[gd] (C) at (5.8,4.0) {$\circ$};
\foreach \j/\a/\b in {0/0/1,1/2/3,2/4/5,3/6/7} {\draw[ed] (L\a)--(A\j); \draw[ed] (L\b)--(A\j);}
\draw[ed] (A0)--(S0); \draw[ed] (A1)--(S0); \draw[ed] (A2)--(S1); \draw[ed] (A3)--(S1);
\draw[ed] (S0)--(M); \draw[ed] (S1)--(M); \draw[ed] (M)--(C); \draw[ed] (L8)--(C);
\node[draw=black!55,rounded corners=2pt,font=\scriptsize,align=center,inner sep=2pt] (O) at (5.8,5.0) {Clifford, Strange twirl:\\ $\rho_\epsilon\mapsto\rho_{f_s(\epsilon)}$, repeat};
\draw[ed,->] (C)--(O);
\foreach \y/\t in {1.0/attach,2.0/square,3.0/merge,4.0/concentrate} \node[font=\scriptsize,text=black!65,anchor=east] at (0.05,\y) {\t};
\begin{scope}[shift={(0.2,-1.25)},font=\scriptsize]
\node[anchor=east] at (-0.05,0) {$\circ\;=$};
\node at (0.25,0.32) {$\alpha$}; \node at (0.25,-0.32) {$\beta$};
\draw (0.5,0.32)--(3.2,0.32); \draw (0.5,-0.32)--(2.45,-0.32);
\node[draw,fill=white,inner sep=1.5pt] at (0.95,0.32) {$U$}; \node[draw,fill=white,inner sep=1.5pt] at (0.95,-0.32) {$U'$};
\fill (1.75,0.32) circle (1.6pt); \draw (1.75,0.32)--(1.75,-0.17);
\node[draw,fill=white,inner sep=1.2pt] at (1.75,-0.32) {$-$};
\node[draw,fill=white,inner sep=1.5pt] at (2.55,-0.32) {$0$};
\node[anchor=west] at (3.2,0.32) {$\propto U\alpha U^\dagger\circ U'\beta U'^\dagger$};
\node[anchor=west,text=black!65] at (2.9,-0.32) {$\mathrm{CSUM}^\dagger$, keep $0$};
\end{scope}
\end{tikzpicture}\\[2pt]
{\small (a)}
\end{minipage}\hfill
\begin{minipage}[b]{0.5\textwidth}\centering
\includegraphics[width=\textwidth]{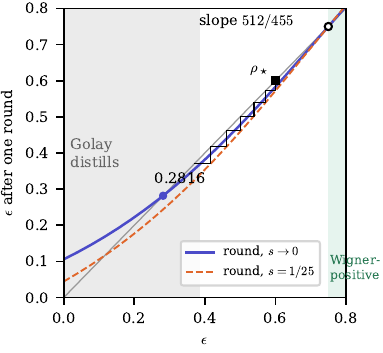}\\[2pt]
{\small (b)}
\end{minipage}
\caption{(a) One round~\eqref{eq:round} of the protocol of \cref{prop:activation}: four copies of $\rho_\epsilon$ and five ancillas~\eqref{eq:helpers} meet in eight junctions, each ancilla paired with a contextual input. (b) The round on the depolarized Strange line. Purple: the limit $f_0$~\eqref{eq:f0}, with slope $512/455$ at the facet $\epsilon=3/4$ and an attracting fixed point $0.2816$ below the Golay threshold $0.387$. Dashed: the exact round at $s=1/25$, which stops just short of the facet. Black: rounds from $\rs$ until the Golay code takes over.}
\label{fig:round}
\end{figure}

The protocol is as follows. First, move a point $u_0$ where $W_\rho$ is negative to the origin with a Weyl operator, and twirl over the $24$ Cliffords that fix $\ket S$. This turns every Wigner-negative qutrit state into a state $\rho_\epsilon$ on the Strange line, with
\begin{equation}\label{eq:reduction}
\epsilon=\tfrac34-\tfrac34\nu,\qquad \nu=-3\,W_\rho(u_0).
\end{equation}
Second, repeat for several rounds. Each round joins four copies of $\rho_\epsilon$ with single-qutrit ancillas by junctions and returns the output to the Strange line with a smaller $\epsilon$ (\cref{fig:round}(a)). Third, once $\epsilon$ is below $0.387$, finish with the Golay code~\cite{Golay}.

\begin{proposition}[Explicit activation]\label{prop:activation}
Let $\rho$ be a Wigner-negative qutrit state, with $W_\rho(u_0)<0$ at some phase point $u_0$. There is $s_0>0$, depending only on $W_\rho(u_0)$, such that for every $0<s\le s_0$ the following holds.\par
(i) Stabilizer operations distill the Strange state from copies of $\rho$ and of the three single-qutrit Wigner-positive states $h_0(s),h_1(s),h_2(s)$ of~\eqref{eq:helpers}.\par
(ii) In particular, this holds for $\rs$ and for every $\rho_\epsilon$ with $3/5\le\epsilon<3/4$.
\end{proposition}

Each round is a filter, built by the rules of \methodsref. With stabilizer ancillas the postselections of a round are incompatible, so it never succeeds (\cref{lem:charge}). The ancillas $h_i(s)$ are therefore stabilizer states with small one-sided \emph{leaks}, weights of order $s$ or $s^2$ on single phase points. At leading order in $s$, the weight of the output at the dead point is a sum of terms
\[
\Tr\bigl[(A_0\otimes\Pi_1\otimes\Pi_2\otimes\Pi_3)\,\rho^{\otimes4}\bigr]=-\nu\,\Tr(\Pi_1\rho)\Tr(\Pi_2\rho)\Tr(\Pi_3\rho),
\]
where each $\Pi_i$ projects onto a stabilizer state whose line avoids the dead point (\cref{lem:leaks}). As $s\to0$ the round therefore acts as $\nu\mapsto\nu/\Lambda$, as in~\eqref{eq:amplify}, with $\Lambda(\epsilon)$ given in~\eqref{eq:f0}. At the facet $\Lambda=455/512$, and $\Lambda<1$ down to $\epsilon=0.2816$, below the Golay threshold (\cref{fig:round}(b)). The ancillas must approach stabilizer states as $W_\rho(u_0)\to0$, and each round succeeds with probability of order $s^2$, so the protocol establishes existence, not a practical rate. The proof is in \cref{sup:activation}.

\begin{corollary}[One qutrit]\label{cor:onefree}
Every contextual single-qutrit state is universal with stabilizer operations and single-qutrit noncontextual ancillas. 
\end{corollary}

\begin{proof}
By \cref{prop:activation}, stabilizer operations on copies of a contextual qutrit state $\rho$ and on single-qutrit ancillas give Strange states of fidelity arbitrarily close to one. Stabilizer operations then turn these Strange states into a non-Clifford gate: two Strange states give a Norell state $(\ket1+\ket2)/\sqrt2$, two Norell states give an equatorial state, which applies $\mathrm{diag}(1,1,-1)$ by state injection~\cite[App.~A]{Golay}, following~\cite{ACB}. Clifford gates with any non-Clifford gate are universal~\cite[App.~D]{CAB}.
\end{proof}

How do these results translate to the stabilizer model, where only stabilizer operations are free? We call a state \emph{distillable} if stabilizer protocols on finitely many copies of it reach, on some branch, fidelity arbitrarily close to one with a fixed pure non-stabilizer state, and \emph{undistillable} otherwise. Here contextuality is not sufficient. On the Strange line, the ternary Golay code distills $\rho_\epsilon$ below $\epsilon\approx0.387$~\cite{Golay}, but between $\rs=(2\Id-A_0)/5$, at $\epsilon=3/5$, and the facet, $\rho_\epsilon$ is contextual and undistillable~\cite{dSZ} (\cref{sup:traps}). In between, its status is open. Such contextual bound magic exists for every odd prime $d$ and every $n$~\cite{dSZ} (\cref{sup:twocopy}). The ancillas of \cref{thm:universal} are Wigner-positive, hence undistillable too. Yet a contextual bound magic state combined with these ancillas is distillable. For the qutrit states above, single-qutrit noncontextual ancillas suffice (\cref{prop:activation}(ii)). Hence the undistillable states form neither a convex set nor one closed under tensor products (\cref{cor:nonconvex}). Moreover, stabilizer protocols map Wigner-positive states only to Wigner-positive states, yet adding any one contextual state to them makes distillation possible, so the Wigner-positive states form a maximal set that stabilizer protocols cannot leave (\cref{cor:maximal}).

\section{Discussion}
Howard et al.\ showed that contextuality is necessary for universal quantum computation with magic states, and suggested that it might also be sufficient~\cite{HWVE}. With stabilizer operations alone it is not, because some contextual states cannot be distilled~\cite{dSZ}. However, once noncontextual preparations are treated as free, by virtue of their classical simulability,  contextuality is both necessary and sufficient (\cref{thm:universal}).

Some cost is unavoidable. Let $H(\rho)$ be the distance of $\rho$ from the noncontextual states in Hilbert's projective metric~\cite{RKW,Regula}. Noncontextual operations cannot increase $H$, even on a single successful branch (\cref{sup:rates}). A violation $\nu'$ obtained from $c$ copies of $\rho$ therefore obeys $2\operatorname{artanh}\nu'\le c\,H(\rho)$, so the number of copies diverges as a noisy contextual state approaches the noncontextual states and $H(\rho)\to0$ (\cref{cor:limits,cor:noisy}). On the Strange line, a further bound limits the number of copies and the success probability together (\cref{prop:acceptance}). These bounds also hold for magic state distillation, since stabilizer operations are noncontextual operations. Several questions also remain open: do single-qudit ancillas suffice for every input, what is the computational power of only stabilizer operations  with contextual bound magic states, and what replaces noncontextual ancillas for qubits, where Pauli measurements are contextual for every state~\cite{Peres90,Mermin90}.

In the magic state model, stabilizer operations are free for two reasons: they are cheap to implement fault-tolerantly~\cite{BK,EK}, and they are easy to simulate on a classical computer~\cite{Gottesman}. Noncontextual operations keep only the second, so \cref{thm:universal} is a statement only about computational power. For sampling problems, free circuits on copies of a noncontextual state can be sampled efficiently; whereas, for every contextual state, the existence of an efficient classical sampler with small multiplicative error would collapse the polynomial hierarchy (\cref{rem:hardness}). Where stabilizer measurements are trusted, violations of noncontextuality inequalities may thus eventually certify computational power, much as violations of Bell inequalities certify entanglement.

The model also has a foundational meaning. Its efficient classical simulation is a noncontextual hidden-variable model, and, in odd dimension, unique for stabilizer operations~\cite{SDSP}. Noncontextual computation is therefore consistent with the extended Church--Turing thesis, which holds that every physically realizable computation can be simulated efficiently by a probabilistic Turing machine~\cite{Deutsch85,BV97}. With copies of any contextual state, noncontextual operations become universal with polynomial overhead (\cref{rem:cost2}). Contextuality, the obstruction to hidden variables found by Bell and by Kochen and Specker~\cite{Bell66,KS67}, is then precisely where the thesis fails, provided quantum computers cannot be simulated efficiently. The question of Einstein and Bohr thus returns as a question about computation, and in this setting a feature that makes quantum mechanics mysterious is precisely the one that makes these computations powerful.

\section*{Acknowledgements}
The author is extremely grateful to Prof. P. S. Satsangi for extensive discussions of the work of Howard et al.~\cite{HWVE} in 2015 and 2016, in which many of the essential ideas behind the constructions in this paper were conveyed. The author also thanks D. P. Srivastava for further discussions on the graph-theoretic modeling of quantum systems, and A. R. Kalra for discussions and earlier collaboration on the corrspondence between quantum and electric circuits.

The author took the assistance of a large language model (Claude Opus 5.5 by Anthropic). The author has checked and takes responsibility for all statements.

\ifn\section*{Methods}\else\appendix\section{Proofs of the main results}\label{app:proofs}\fi
\msub{Conventions}
Throughout, $d$ is an odd prime, $D=d^n$ for $n$ qudits and $\omega=e^{2\pi i/d}$, and we divide by $2$ modulo $d$. The Weyl operators are $T_{(z,x)}\ket j=\omega^{z\cdot(j+x/2)}\ket{j+x}$ for $z,x\in\mathbb Z_d^n$. The phase-point operators are $A_v=T_vA_0T_v^\dagger$, with $A_0\ket j=\ket{-j}$, and the Wigner function is $W_\rho(v)=D^{-1}\Tr(A_v\rho)$~\cite{Gross}. We use $\Tr A_u=1$, $\Tr(A_uA_v)=D\,\delta_{uv}$ and $\sum_uA_u=D\,\Id$, so that $\rho=\sum_uW_\rho(u)A_u$. Each $A_u$ is a Hermitian unitary with eigenvalues $\pm1$, and the phase-point operators of a composite system are tensor products of the phase-point operators of its parts.

A Clifford unitary $U$ acts on phase space by an affine symplectic map $g$, that is, $UA_vU^\dagger=A_{g(v)}$. Conversely, every such map is implemented by a Clifford unitary, unique up to a phase. A pure state is Wigner-positive only if it is a stabilizer state~\cite{Gross}. A completely positive map $\mathcal L$ acts on Wigner functions by the kernel $K_{\mathcal L}(y|u)=W_{\mathcal L(A_u)}(y)$. We write $[\cdot]$ for $1$ if the condition in brackets holds and $0$ otherwise. For one qudit, $P_\pm=(\Id\pm A_0)/2$ are the projectors of the parity measurement, and the violation of a state $\rho$ is $\nu=-\Tr(A_0\rho)$, so that $\Tr(P_\pm\rho)=(1\mp\nu)/2$.

\msub{Classical simulation}
Consider a circuit of noncontextual operations. Its classical simulation first samples a phase point from the product of the Wigner functions of the prepared states. Each of these Wigner functions is a probability distribution on at most $d^{4}$ points, or $d^{2k}$ for $k$-qudit ancillas. The simulation then propagates the point through the circuit, since Clifford unitaries act on phase space by affine symplectic maps and stabilizer measurements act by nonnegative transition probabilities~\cite{VFGE,ME}. Each step takes time polynomial in the number of qudits. To postselect on an event of probability at least $1/\mathrm{poly}$, the simulation repeats until the event occurs, which takes polynomially many repetitions on average.

\msub{Teleportation}
\begin{proof}[Proof of \cref{lem:teleport}]
The proof is a standard computation, which also gives the success probability and shows that $\mathcal L$ may act on part of a larger register.

\emph{The Choi operator.} Let $\ket\Phi=D^{-1/2}\sum_j\ket{jj}$ and $J_{\mathcal L}=(\mathrm{id}\otimes\mathcal L)(\proj\Phi)$. Write $\bar u=(-z,x)$ for $u=(z,x)$. Since $A_{(z,x)}\ket j=\omega^{z\cdot(k-j)}\ket k$ with $k=2x-j$, one has $A_u^{\mathsf T}=A_{\bar u}$. The identity $\bra\Phi X\otimes Y\ket\Phi=D^{-1}\Tr(X^{\mathsf T}Y)$ then gives $\bra\Phi A_u\otimes A_w\ket\Phi=[w=\bar u]$. Hence $\proj\Phi=D^{-2}\sum_uA_{\bar u}\otimes A_u$, and therefore $J_{\mathcal L}=D^{-2}\sum_uA_{\bar u}\otimes\mathcal L(A_u)$, with Wigner function $W_{J_{\mathcal L}}(\bar u,y)=D^{-2}K_{\mathcal L}(y|u)$. So $J_{\mathcal L}$ is positive semidefinite because $\mathcal L$ is completely positive, and Wigner-positive when $K_{\mathcal L}\ge0$.

\emph{Applying $\mathcal L$.} The same identity gives $\bra\Phi A_w\otimes A_{\bar u}\ket\Phi=[w=u]$. Projecting $\rho=\sum_wW_\rho(w)A_w$ and the first register of $J_{\mathcal L}$ onto $\ket\Phi$ therefore keeps only the terms with $w=u$, and leaves $D^{-2}\sum_uW_\rho(u)\,\mathcal L(A_u)=D^{-2}\mathcal L(\rho)$~\cite{Watrous}. With the state $J_{\mathcal L}/\Tr J_{\mathcal L}$ in place of $J_{\mathcal L}$, the trace of the output, $\Tr\mathcal L(\rho)/(D^2\Tr J_{\mathcal L})$, is the probability of success. The projection onto $\ket\Phi$ is a Clifford unitary followed by a postselected computational-basis measurement, since $(F^\dagger\otimes\Id)\,\mathrm{CSUM}^\dagger\ket\Phi=\ket{0\cdots0}$ qudit by qudit, where $F$ is the Fourier gate. Teleporting only the qudits on which $\mathcal L$ acts implements $\mathcal L\otimes\mathrm{id}$, with kernel $K_{\mathcal L}\otimes\delta$, where $\delta(y'|u')=[y'=u']$.

\emph{The converse.} Clifford unitaries move phase points by affine symplectic maps. Stabilizer states and the effects $\proj j$ of computational-basis measurements have Wigner functions that are uniform on affine subspaces, and partial traces take marginals. Every postselected stabilizer operation with Wigner-positive states appended therefore acts on Wigner functions by a nonnegative kernel~\cite{VFGE,ME}.
\end{proof}

\msub{The junction}
The junction applies $\mathrm{CSUM}^\dagger$ to two qudits, measures the second in the computational basis and keeps the outcome $0$. For every odd prime $d$, the junction maps $X\otimes Y$ to the entrywise product $X\circ Y$, and
\[
W_{X\circ Y}(z,x)=\sum_{z_1+z_2=z}W_X(z_1,x)\,W_Y(z_2,x).
\]
Indeed, $\mathrm{CSUM}\ket{k,0}=\ket{k,k}$, so the unnormalized output has entries
\[
\bra{j,0}\mathrm{CSUM}^\dagger(X\otimes Y)\,\mathrm{CSUM}\ket{k,0}=\bra{jj}X\otimes Y\ket{kk}=X_{jk}Y_{jk}.
\]
From the matrix elements of $A_{(z,x)}$ (proof of \cref{lem:teleport}) one gets $A_{(z_1,x_1)}\circ A_{(z_2,x_2)}=[x_1=x_2]\,A_{(z_1+z_2,x_1)}$. Expanding $X=\sum_vW_X(v)A_v$ and $Y=\sum_vW_Y(v)A_v$ then gives the convolution. So the junction keeps the common value of $x$ and adds the values of $z$. In particular, the pairs of input points that the junction sends to the origin are $((t,0),(-t,0))$ with $t\in\mathbb Z_d$.

\emph{Sector weights.} The parity splits the space of one qudit into three sectors. The reflection $A_0$ fixes $\ket0$, and on each pair $\{\ket j,\ket{-j}\}$ with $j\ne0$ it has the even eigenvector $(\ket j+\ket{-j})/\sqrt2$ and the odd eigenvector $(\ket j-\ket{-j})/\sqrt2$. Let $k_0=\proj0$, $q=(d-1)/2$ and $P_E=P_+-k_0$, the projector onto the even pair states, so that $P_-$ projects onto the odd ones. The maps $\mathcal M_1$ and $\mathcal M_2$ of the amplifier output operators of the form $X=w_0\,k_0+w_e\,P_E+w_o\,P_-$, and we call $(w_0,w_e,w_o)$ the sector weights of $X$. In the basis $\{\ket j,\ket{-j}\}$ of each pair, $X$ has diagonal entries $(w_e+w_o)/2$ and off-diagonal entries $(w_e-w_o)/2$. The entrywise product multiplies the entry at $\ket0$, the diagonal entries and the off-diagonal entries separately, so on sector weights the junction acts by
\begin{equation}\label{eq:sectorjunction}
w_0''=w_0\,w_0',\qquad w_e''=\tfrac12(w_e\,w_e'+w_o\,w_o'),\qquad w_o''=\tfrac12(w_e\,w_o'+w_o\,w_e').
\end{equation}
Since $A_{(s,x)}$ maps $\ket j$ to a multiple of $\ket{2x-j}$, the Wigner function of $X$ takes only three values,
\[
W_X(0)=\frac{w_0+q(w_e-w_o)}d,\qquad W_X(t,0)=\frac{w_0-(w_e-w_o)/2}d\quad(t\ne0),\qquad W_X(s,x)=\frac{w_e+w_o}{2d}\quad(x\ne0).
\]
For $x\ne0$ only the diagonal entry at $j=x$ contributes, and for $x=0$ the entries $X_{-j,j}$ contribute with the phases $\omega^{-2tj}$, which sum to $d-1$ for $t=0$ and to $-1$ otherwise. In particular, $X/\Tr X$ has the violation
\begin{equation}\label{eq:sectornu}
\nu=\frac{q\,w_o-w_0-q\,w_e}{w_0+q\,w_e+q\,w_o},\qquad\text{so}\qquad \frac{1+\nu}{1-\nu}=\frac{q\,w_o}{w_0}\quad\text{when }w_e=0.
\end{equation}

\msub{Designing circuits}
All our circuits are trees of junctions and Clifford unitaries, with copies of the input and noncontextual ancillas at the leaves, and all of them are designed and checked in the same way. We use the network language of the main text: a phase point $(z,x)$ is the operating point of a port, with current $z$ and voltage $x$, the dead point is the origin, and an input is dead when it is at the dead point. By \cref{lem:teleport} and the junction formula, the unnormalized output is a sum over the assignments of operating points to the leaves that are consistent with the junctions, and each term is the product of the Wigner functions of the leaves. Two facts about a junction then control the design. The weight of its output at the dead point collects only configurations with zero voltage and opposite currents, and the trace of its output is the overlap of the voltage distributions of its two inputs, that is, of the diagonals of the inputs, since $\sum_zA_{(z,x)}=d\proj x$.

Three rules follow. Firstly, a configuration in which no copy of the input is dead must not reach the dead point, at least at leading order in any small parameter of the ancillas. The circuit is then a filter, and the weight of its output at the dead point is a sum of terms, each the weight of one copy at the dead point times nonnegative weights of the other leaves. Secondly, the response of each map to a dead input should lie at zero voltage, since only there can it reach the dead point. Thirdly, at the facet the gain $g$ of~\eqref{eq:amplify} is the weight that the responses to dead inputs and to the other inputs place together on opposite currents at zero voltage, and the trace $p$ is the overlap of the voltage distributions of the responses to inputs that are not dead. A design aims at $\Lambda=p/g<1$.

The rules have a direct interpretation in terms of the noncontextuality inequality~\eqref{eq:violation}. A filter evaluates the violation on one copy while the other copies supply nonnegative weights, ideally the probabilities of passing stabilizer measurements. In the activation round of \cref{prop:activation} this holds literally: at leading order each term is proportional to $\Tr[(A_0\otimes\Pi\otimes\Pi\otimes\Pi)\,\rho^{\otimes4}]$, with $\Pi$ projectors onto stabilizer states (\cref{lem:leaks}). In that round, stabilizer ancillas give no consistent configuration at all, small one-sided leaks repair the round, and at leading order the only repairs that reach the dead point put one copy at its own dead point. Checking a circuit against the rules is a finite computation of kernels, coincidences and overlaps.

\msub{Three noncontextual operations}
The three circuits of the main text are given in the following lemma.

\begin{lemma}[Three Wigner-positive operations]\label{lem:twoport}
There are completely positive maps with nonnegative Wigner kernels, acting on one qudit and with the following properties.
\begin{enumerate}[label=(\alph*),leftmargin=*,itemsep=2pt]
\item \emph{Pair reduction.} A map $\mathcal N$ such that $\mathcal L=\mathrm{junction}\circ(\mathcal N\otimes\mathcal N)$ has $K_{\mathcal L}(0|u)=(d-1)^2[u=0]$, so $\mathcal L$ reduces two qudits to one, and only the dead point of the input feeds the dead point of the output.
\item \emph{Amplifier.} Maps $\mathcal M_1$ and $\mathcal M_2$ such that $\mathcal L=\mathrm{junction}\circ(\mathcal M_1\otimes\mathcal M_2)$ has
\[
K_{\mathcal L}(0|u_1,u_2)=\tfrac{d^2-1}d\bigl([u_1=0]+[u_2=0]+(d-1)[u_1=u_2=0]\bigr),
\]
and $\mathcal L$ maps two copies of a qudit state with violation $\nu$ to a state with violation $\nu'$ given by~\eqref{eq:amplify2}, which exceeds $\nu$ for $0<\nu<1$, has slope $(d+1)/d$ at $\nu=0$ and the fixed point $\nu=1$.
\item \emph{Transducer.} Let $\tau$ be any state of $m$ qudits. The transducer maps one qudit to $m$ qudits,
\[
\Ou_\tau(X)=\Tr(P_-X)\,\tau+\Tr(P_+X)\,\Id_{d^m}.
\]
For a qudit state with violation $\nu$, the normalized output of $\Ou_\tau$ is
\[
\frac{(1+\nu)\tau+(1-\nu)\Id}{(1+\nu)+(1-\nu)d^m},
\]
which tends to $\tau$ as $\nu\to1$.
\end{enumerate}
\end{lemma}

The maps are as follows, with $k_0=\proj0$ and $q=(d-1)/2$ as in the subsection on the junction. For the pair reduction, let $R=\sum_{t=1}^{q}A_{(t,0)}+\tfrac{d+1}2(\Id-k_0)$ and
\[
\mathcal N(X)=\Tr(P_+X)\,\frac{(d-1)R+(d-1)A_0}d+\Tr(P_-X)\,\frac{(d+1)R-(d-1)A_0}d .
\]
For the amplifier,
\[
\begin{aligned}
\mathcal M_1(X)&=\Tr(P_+X)\,\tfrac2d\bigl(k_0+(d-1)P_+\bigr)+\Tr(P_-X)\,\tfrac{2(d+1)}d\,(P_+-k_0),\\
\mathcal M_2(X)&=\Tr(P_+X)\,2(d-1)\bigl(k_0+P_-/d\bigr)+\Tr(P_-X)\,\tfrac{2(d+1)}d\,P_- .
\end{aligned}
\]
The transducer $\Ou_\tau$ is given in \cref{lem:twoport}(c).

\begin{proof}[Proof of \cref{lem:twoport}]
We use the following values, which follow from the conventions: $\Tr(P_\pm A_0)=\pm(d\pm1)/2$, $\Tr(P_\pm A_u)=\tfrac12$ for $u\ne0$, $W_{k_0}=[x=0]/d$ and $W_{P_\pm}(u)=(1/d\pm[u=0])/2$.

(a) We show that $\mathcal N$ has a nonnegative kernel, that $\mathcal N$ is completely positive, and that only the dead point of the input of $\mathcal L$ feeds the dead point of the output of $\mathcal L$.

\emph{The kernel.} Write $\sigma_\pm=((d\mp1)R\pm(d-1)A_0)/d$ for the two prepared operators. Since $W_{A_v}$ is $1$ at $v$ and $0$ elsewhere, while $W_{\Id-k_0}=[x\ne0]/d$, the Wigner function of $R$ takes three values. It is $1$ at $(t,0)$ for $1\le t\le q$, $0$ at the origin and at $(t,0)$ for $t>q$, and $(d+1)/(2d)$ where $x\ne0$. From the traces above, $\mathcal N(A_0)=(d-1)A_0$ and $\mathcal N(A_u)=R$ for $u\ne0$, so $K_{\mathcal N}(y|u)=(d-1)\,[u=0][y=0]+[u\ne0]\,W_R(y)\ge0$.

\emph{Complete positivity.} The map $\mathcal N$ measures the parity and prepares $\sigma_+$ or $\sigma_-$, so it suffices that $\sigma_+$ and $\sigma_-$ are positive semidefinite. Since $A_{(t,0)}\ket j=\omega^{-2tj}\ket{-j}$, the operators $R$, $A_0$ and $\sigma_\pm$ are block diagonal on $\ket0$ and on the pairs $\{\ket j,\ket{-j}\}$. Every $A_{(t,0)}$ and $A_0$ fixes $\ket0$, so on $\ket0$ the entries of $R$ and $\sigma_\pm$ are $q$ and $((d\mp1)q\pm(d-1))/d\ge0$. On a pair, $A_{(t,0)}$ and $A_0$ swap $\ket j$ and $\ket{-j}$, so only the term $\tfrac{d+1}2(\Id-k_0)$ of $R$ contributes to the diagonal. The block of $d\,\sigma_\pm/(d\mp1)$ has both diagonal entries equal to $a=(d+1)/2$ and an off-diagonal entry of the form $s_j\pm(d-1)/(d\mp1)$, where $s_j$ is a sum of $q$ roots of unity. The block is positive semidefinite because $|s_j|\le q=a-1$ and $(d-1)/(d\mp1)\le1$. So $\mathcal N$ is completely positive ($\mathcal N$ is not trace preserving, which \cref{lem:teleport} allows).

\emph{The dead point.} By the junction, the output of $\mathcal L$ at the origin collects the pairs $((t,0),(-t,0))$ of outputs of the two copies of $\mathcal N$. For $t\ne0$ one of $t$ and $-t$ lies in $\{q+1,\dots,d-1\}$, where $K_{\mathcal N}(\,\cdot\,|u)$ vanishes for every $u$, so only the pair $((0,0),(0,0))$ contributes, giving $K_{\mathcal L}(0|u_A,u_B)=K_{\mathcal N}(0|u_A)\,K_{\mathcal N}(0|u_B)=(d-1)^2[u_A=u_B=0]$. Applied to two qudits of a larger register, $\mathcal L$ has kernel $K_{\mathcal L}\otimes\delta$ (\cref{lem:teleport}), so only the dead point of the whole register feeds the dead point of the output of $\mathcal L$.

(b) \emph{Complete positivity.} The four prepared operators are positive semidefinite: $k_0+(d-1)P_+$ and $k_0+P_-/d$ are sums of positive operators, $P_-$ is a projector, and so is $P_+-k_0$, because $A_0\ket0=\ket0$.

\emph{The kernels.} Using the traces above, one finds
\[
\begin{aligned}
\mathcal M_1(A_0)&=(d+1)\,k_0, & \mathcal M_1(A_u)&=\mu_1=2P_+-k_0,\\
\mathcal M_2(A_0)&=(d^2-1)\,k_0, & \mathcal M_2(A_u)&=\mu_2=(d-1)k_0+2P_-
\end{aligned}
\]
for $u\ne0$, with $W_{\mu_1}=[u=0]+[x\ne0]/d$ and $W_{\mu_2}=[x=0]-[u=0]+[x\ne0]/d$. All four Wigner functions are nonnegative, so the kernels of $\mathcal M_1$ and $\mathcal M_2$ are nonnegative. The responses to a dead input, $\mathcal M_i(A_0)\propto k_0$, lie on the column $x=0$. On this column $W_{\mu_1}$ is supported on the origin alone and $W_{\mu_2}$ on the rest of the column, so the pairs $((t,0),(-t,0))$ contribute nothing when neither input is dead. These properties are the first two design rules above. If only $u_1=0$, the junction pairs $W_{\mathcal M_1(A_0)}=(d+1)/d$ on the column with $W_{\mu_2}=1$ at the $d-1$ points with $t\ne0$, which gives $(d^2-1)/d$. If only $u_2=0$, it pairs $W_{\mu_1}(0)=1$ with $W_{\mathcal M_2(A_0)}(0)=(d^2-1)/d$. If both inputs are dead, all $d$ pairs contribute $(d+1)(d^2-1)/d^2$ each. These three cases give the stated $K_{\mathcal L}(0|u_1,u_2)$.

\emph{The violation of the output.} For a state $\rho_i$ with violation $\nu_i$ one has $\Tr(P_\pm\rho_i)=(1\mp\nu_i)/2$, so
\[
\mathcal M_1(\rho_1)=(1-\nu_1)\,k_0+\tfrac{2(d+\nu_1)}d\,P_E,\qquad \mathcal M_2(\rho_2)=(d-1)(1-\nu_2)\,k_0+\tfrac{2(d+\nu_2)}d\,P_-.
\]
By~\eqref{eq:sectorjunction} the output has the sector weights $w_0''=(d-1)(1-\nu_1)(1-\nu_2)$, $w_e''=0$ and $w_o''=2(d+\nu_1)(d+\nu_2)/d^2$. Hence, by~\eqref{eq:sectornu},
\[
\frac{1+\nu'}{1-\nu'}=\frac{q\,w_o''}{w_0''}=\frac{(d+\nu_1)(d+\nu_2)}{d^2(1-\nu_1)(1-\nu_2)},
\]
which is~\eqref{eq:amplify2} for $\nu_1=\nu_2=\nu$. The violation grows because $(d+\nu)^2-d^2(1-\nu)(1+\nu)=2d\nu+(d^2+1)\nu^2>0$ for $\nu>0$, so the odds of the output exceed the odds $(1+\nu)/(1-\nu)$ of the input. Near $\nu=0$ the two sides of the odds form of~\eqref{eq:amplify2} are $1+2\nu'$ and $1+2\nu(d+1)/d$, which gives the slope $(d+1)/d$. Write $Q(\nu)=(d^2+1)\nu^2-2d(d-1)\nu+2d^2>0$ for the denominator of~\eqref{eq:amplify2}. Then $1-\nu'=2d^2(1-\nu)^2/Q(\nu)$, so iterated rounds converge to $\nu=1$, quadratically at the end. Since $\mathcal M_1$ and $\mathcal M_2$ depend on their input only through $\Tr(P_\pm X)=(1\mp \nu)/2$, the rounds apply to any qudit states with the given violations, without a twirl.

\emph{Optimality.} Consider any completely positive map $X\mapsto\Tr(P_+X)\sigma_++\Tr(P_-X)\sigma_-$ with nonnegative kernel and with $\sigma_\pm$ in the zero and even sectors. The output of such a map on a state with violation $\nu$ is $\mu-(\nu/d)(\delta-\mu)$, with $\mu=(\sigma_++\sigma_-)/2$ and $\delta=((d+1)\sigma_+-(d-1)\sigma_-)/2$. Three constraints follow. Nonnegativity of $W_\mu$ on the column gives $w_e(\mu)\le2w_0(\mu)$. Nonnegativity of $W_\delta$ off the column gives $w_e(\delta)\ge0$. Positivity of $d\,\sigma_-=(d+1)\mu-\delta$ gives $w_0(\delta)\le(d+1)w_0(\mu)$. The output therefore has $w_e\le2w_0(\mu)(1+\nu/d)$ and $w_0\ge w_0(\mu)(1-\nu)$, so $w_e/w_0\le2(d+\nu)/(d(1-\nu))$, with equality for $\mathcal M_1$. In the same way, with the dead-point value of $W_\mu$ in place of the column value, a map into the zero and odd sectors has $w_o/w_0\le2(d+\nu)/(d(d-1)(1-\nu))$, with equality for $\mathcal M_2$. The odds of the output of the junction are $q/2$ times the product of the two ratios. Hence, among such pairs of maps, $\mathcal M_1$ and $\mathcal M_2$ give the largest $\nu'$ for every $\nu$.

(c) \emph{Complete positivity.} The transducer measures the parity and prepares $\tau$ or $\Id$, both positive semidefinite, so the transducer is completely positive. The branch that prepares $\Id$ is not normalized, which \cref{lem:teleport} allows. Like $\mathcal M_1$ and $\mathcal M_2$, the transducer depends on its input only through $\Tr(P_\pm X)$.

\emph{The kernel.} Since $W_{\Id}(y)=d^{-m}$,
\[
K_{\Ou_\tau}(y|0)=\tfrac12\bigl[(1-d)\,W_\tau(y)+(1+d)\,d^{-m}\bigr],\qquad K_{\Ou_\tau}(y|u)=\tfrac12\bigl[W_\tau(y)+d^{-m}\bigr]\quad(u\ne0).
\]
Every $m$-qudit phase-point operator has eigenvalues $\pm1$, so $|W_\tau(y)|\le d^{-m}$, hence $K(y|0)\ge d^{-m}$ and $K(y|u)\ge0$.

\emph{The output.} For a qudit state $X$ with violation $\nu$, let $\alpha=\Tr(P_-X)=(1+\nu)/2$. Then $\Ou_\tau(X)=\alpha\tau+(1-\alpha)\Id$, of trace $T=\alpha+(1-\alpha)d^m\ge1$. The normalized output differs from $\tau$ by $(1-\alpha)(\Id-d^m\tau)/T$, so the trace distance of the normalized output to $\tau$ is at most $(1-\alpha)d^m$, and for pure $\tau$ the fidelity of the normalized output with $\tau$ is $1/T$.
\end{proof}

\msub{Universality with two-qudit ancillas}
\emph{Injection.} Let $M$ be a diagonal non-Clifford gate in the third level of the Clifford hierarchy, a qudit version of the qubit $\pi/8$ gate~\cite{HV,CAB}. For $d\ge5$ we take $M=\mathrm{diag}(\omega^{j^3})$, and for $d=3$ a diagonal gate with ninth roots of unity. Let $\ket{M_0}=M\ket+$, with $\ket+=d^{-1/2}\sum_j\ket j$. A deterministic stabilizer operation consumes one copy of $\ket{M_0}$ and applies a non-Clifford gate to a data qudit~\cite[Thm.~5]{CAB}.

Consider $d\ge5$. Apply $\mathrm{CSUM}$ from a data qudit $\ket\phi=\sum_j\phi_j\ket j$ to $\ket{M_0}$ and measure the second qudit, with outcome $c$. The data qudit is left in
\[
\sum_j\phi_j\,\omega^{(c-j)^3}\ket j=\omega^{c^3}C_cM^\dagger\ket\phi,\qquad C_c=\mathrm{diag}(\omega^{3cj^2-3c^2j}).
\]
In odd dimension a diagonal gate with quadratic phases is a Clifford gate, so the correction $C_c^\dagger$ leaves $M^\dagger\ket\phi$ for every outcome. With $M^\dagger\ket+$ in place of $\ket{M_0}$, the same circuit with the correction $C_c$ applies $M$. The gate $M$ is not a Clifford gate. Indeed, the shift $X\ket j=\ket{j+1}$ satisfies
\[
MXM^\dagger=X\,\mathrm{diag}(\omega^{3j^2+3j+1}),
\]
and $3\ne0$ in $\mathbb Z_d$ for $d\ge5$, so the right-hand side is not proportional to a Weyl operator.

\begin{proof}[Proof of \cref{thm:universal}]
\emph{Preparing $\ket{M_0}$.} Let $\rho$ be a Wigner-negative state of $n$ qudits. A Weyl shift moves a point where $W_\rho$ is negative to the origin. Apply the pair reduction of \cref{lem:twoport}(a) $n-1$ times, each time to two qudits of the register. Each application has kernel $K_{\mathcal L}\otimes\delta$ and multiplies the weight at the dead point by $(d-1)^2$, so the unnormalized output qudit has $W(0)=(d-1)^{2(n-1)}W_\rho(0)<0$. The branch of the reductions therefore has positive probability, and the normalized qudit has $\nu>0$. Rounds of the amplifier on two such qudits at a time drive $\nu$ to $1$ (\cref{lem:twoport}(b)). The transducer $\Ou_\tau$ with $\tau=\proj{M_0}$ and $m=1$ then outputs $\tau$ mixed with the maximally mixed state. The trace distance $\eta$ of this output to $\tau$ equals the infidelity of the output with $\tau$, which tends to zero (\cref{lem:twoport}(c)). The maps $\mathcal N$, $\mathcal M_1$, $\mathcal M_2$ and $\Ou_\tau$ act on one qudit and the junctions are stabilizer operations, so by \cref{lem:teleport} all ancillas are two-qudit states.

\emph{Using $\ket{M_0}$.} With a copy within trace distance $\eta$ of $\ket{M_0}$, the injection applies the non-Clifford gate $M^\dagger$ up to trace distance $\eta$. This holds uniformly over the input of the data qudit and any reference system, since trace distance does not increase under channels. In prime dimension the Clifford gates together with any non-Clifford gate are universal~\cite[App.~D]{CAB}. We therefore implement a circuit that uses the non-Clifford gate at most $r$ times with error at most $r\eta$, which we can make as small as desired. Every postselection occurs while we prepare a copy of $\ket{M_0}$. The success probability of the preparation depends on $\rho$ and $\eta$ but not on the computation. Failures are heralded, so we repeat the preparation until it succeeds. The converse is \cref{prop:necessity}.
\end{proof}

\msub{Necessity}
Let $\mathcal L$ be a completely positive map on $m$ qudits and $G$ a unitary on them. We say that $\mathcal L$ implements $G$ to accuracy $\eta$ if, for every state $\rho$ of a reference system and the $m$ qudits, the output $(\mathrm{id}\otimes\mathcal L)(\rho)$ is nonzero and, after normalization, lies within trace distance $\eta$ of $(\Id\otimes G)\rho(\Id\otimes G)^\dagger$.

\begin{proposition}[Necessity]\label{prop:necessity}
Let $\mathcal L$ be a map implemented by stabilizer operations, postselection included, on copies of a Wigner-positive state and on Wigner-positive ancillas, each on any number of qudits. Suppose that $\mathcal L$ implements a unitary $G$ on $m$ qudits to accuracy $\eta$. Then
\begin{equation}\label{eq:etastar}
\eta\ \ge\ \eta^\ast(G)=\tfrac12\max\Bigl(0,\,-\min_{u,y}K_G(y|u)\Bigr),\qquad K_G(y|u)=W_{GA_uG^\dagger}(y),
\end{equation}
and $\eta^\ast(G)>0$ for every non-Clifford $G$. Hence no Wigner-positive state is universal, even with Wigner-positive ancillas of any size.
\end{proposition}

\begin{proof}
\emph{The bound.} The copies of the state and the ancillas are all Wigner-positive, so by the converse in \cref{lem:teleport} the map $\mathcal L$ has a nonnegative kernel, and the Choi operator $J_{\mathcal L}$ of $\mathcal L$ is Wigner-positive. Take for $\rho$ the maximally entangled state $\proj\Phi$ of the reference and the $m$ qudits. The output on $\proj\Phi$ is $J_{\mathcal L}$, which is nonzero by assumption, so the normalized Choi operator $\sigma$ is a Wigner-positive state. The target is the Choi state $\tau=J_G$ of $G$, a pure state with $W_\tau(\bar u,y)=d^{-2m}K_G(y|u)$ by the proof of \cref{lem:teleport}. Every phase-point operator $A_v$ of the $2m$ qudits has eigenvalues $\pm1$, so
\[
d^{2m}\bigl(W_\sigma(v)-W_\tau(v)\bigr)=\Tr\bigl(A_v(\sigma-\tau)\bigr)\le\|\sigma-\tau\|_1 .
\]
Since $W_\sigma\ge0$, we obtain $\eta\ge\tfrac12\|\sigma-\tau\|_1\ge-\tfrac12d^{2m}W_\tau(v)$ for every $v$, which is~\eqref{eq:etastar}.

\emph{Clifford gates.} It remains to show that $K_G\ge0$ only for Clifford unitaries $G$. If $K_G\ge0$, then $\tau$ is a pure Wigner-positive state, hence a stabilizer state~\cite{Gross}. The reduced state of $\tau$ on the $m$ qudits is maximally mixed, so no element of the stabilizer group of $\tau$ other than the identity acts on the $m$ qudits alone. Hence distinct elements of the group have distinct parts on the reference, since the quotient of two elements with the same part on the reference acts on the $m$ qudits alone. The group has $d^{2m}$ elements up to phases, so these parts run over all Weyl operators of the reference. In particular, since $T_{(z,x)}^{\mathsf T}=T_{(z,-x)}$, for every $u$ the group contains an operator $S_u=T_u^{\mathsf T}\otimes T'_u$, with $T'_u$ a Weyl operator up to a phase. The unitary $V_u=T_u^{\mathsf T}\otimes GT_u^\dagger G^\dagger$ also fixes $\tau$, since $(T^{\mathsf T}\otimes\Id)\ket\Phi=(\Id\otimes T)\ket\Phi$ for every $T$. Hence $S_u^\dagger V_u=\Id\otimes T_u'^\dagger GT_u^\dagger G^\dagger$ fixes $\tau$, a state of full Schmidt rank, so $S_u^\dagger V_u=\Id$. Thus $GT_u^\dagger G^\dagger=T'_u$ for every $u$, so $G$ maps every Weyl operator to a Weyl operator up to a phase, and $G$ is a Clifford unitary. Since every universal gate set contains a non-Clifford gate, no Wigner-positive state is universal.
\end{proof}

\ifn

\msub{Data availability}
No data sets were generated or analysed in this study.
\fi

{\small
\bibliographystyle{unsrtnat}
\bibliography{refs}
}

\clearpage
\section*{Supplemental Material}
\Cref{sup:networks} reviews the network-theoretic terms used in the main text. \Cref{sup:distill} discusses the cost of the protocols, the hardness of sampling and related work. \Cref{sup:activation} proves \cref{prop:activation}. \Cref{sup:traps} introduces traps and proves that, in every odd prime dimension, the undistillable states are not convex and the Wigner-positive states form a maximal trap. \Cref{sup:twocopy} gives self-contained proofs of the facts about the two-copy trap of~\cite{dSZ} that we use. \Cref{sup:rates} proves the limits on activation and distillation.

\setcounter{theorem}{0}\renewcommand{\thetheorem}{S\arabic{theorem}}\setcounter{proposition}{0}\renewcommand{\theproposition}{S\arabic{proposition}}\setcounter{corollary}{0}\renewcommand{\thecorollary}{S\arabic{corollary}}
\setcounter{lemma}{0}\renewcommand{\thelemma}{S\arabic{lemma}}\setcounter{remark}{0}\renewcommand{\theremark}{S\arabic{remark}}
\setcounter{equation}{0}\renewcommand{\theequation}{S\arabic{equation}}
\setcounter{figure}{0}\renewcommand{\thefigure}{S\arabic{figure}}
\setcounter{section}{0}\renewcommand{\thesection}{S\arabic{section}}
\renewcommand{\theHtheorem}{S\arabic{theorem}}\renewcommand{\theHproposition}{S\arabic{proposition}}\renewcommand{\theHcorollary}{S\arabic{corollary}}\renewcommand{\theHlemma}{S\arabic{lemma}}\renewcommand{\theHremark}{S\arabic{remark}}\renewcommand{\theHequation}{S\arabic{equation}}\renewcommand{\theHfigure}{S\arabic{figure}}\renewcommand{\theHsection}{S\arabic{section}}

\section{A short review of network theory}\label[supsec]{sup:networks}

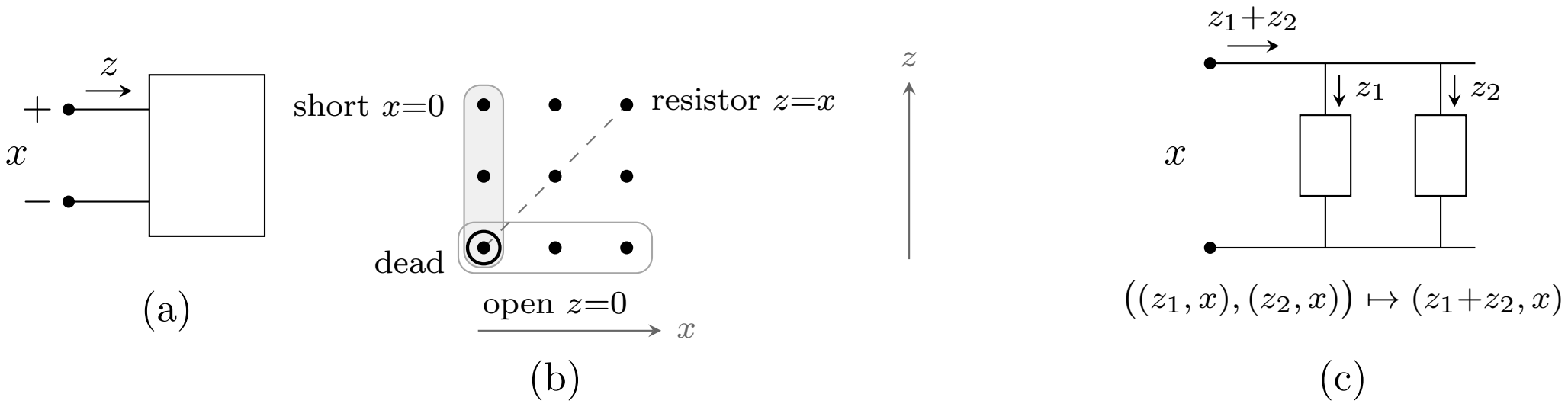
\begin{figure}[tbp]
\centering
\begin{tikzpicture}[font=\small,>=stealth]
\begin{scope}
  \draw (0.7,0.1) rectangle (1.7,1.5);
  \draw (0,1.2)--(0.7,1.2); \draw (0,0.4)--(0.7,0.4);
  \fill (0,1.2) circle (1.5pt) node[left] {$+$}; \fill (0,0.4) circle (1.5pt) node[left] {$-$};
  \draw[->] (0.15,1.36)--(0.55,1.36) node[midway,above] {$z$};
  \node at (-0.45,0.8) {$x$};
  \node at (0.85,-0.55) {(a)};
\end{scope}
\begin{scope}[shift={(3.6,0)}]
  \def\u{0.62}
  \draw[black!35,rounded corners=4pt,fill=black!6] (-0.17,-0.17) rectangle (0.17,2*\u+0.17);
  \draw[black!35,rounded corners=4pt] (-0.22,-0.22) rectangle (2*\u+0.22,0.22);
  \draw[dashed,black!55] (0,0)--(2*\u,2*\u);
  \foreach \i in {0,1,2} \foreach \j in {0,1,2} \fill (\i*\u,\j*\u) circle (1.6pt);
  \draw[thick] (0,0) circle (4pt);
  \node[font=\scriptsize,anchor=east] at (-0.2,2*\u) {short $x{=}0$};
  \node[font=\scriptsize,anchor=north] at (\u,-0.25) {open $z{=}0$};
  \node[font=\scriptsize,anchor=west] at (2*\u+0.08,2*\u+0.05) {resistor $z{=}x$};
  \node[font=\scriptsize,anchor=east] at (-0.2,-0.12) {dead};
  \draw[->,black!60] (-0.05,-0.72)--(2*\u+0.3,-0.72) node[right,font=\scriptsize] {$x$};
  \draw[->,black!60] (2*\u+2.45,-0.1)--(2*\u+2.45,2*\u+0.2) node[above,font=\scriptsize] {$z$};
  \node at (\u,-1.15) {(b)};
\end{scope}
\begin{scope}[shift={(9.9,0)}]
  \draw (0,1.6)--(2.3,1.6); \draw (0,0)--(2.3,0);
  \fill (0,1.6) circle (1.5pt); \fill (0,0) circle (1.5pt);
  \foreach \c/\l in {1.0/1,2.0/2} {
    \draw (\c,1.6)--(\c,1.15); \draw (\c,0.45)--(\c,0);
    \draw (\c-0.22,0.45) rectangle (\c+0.22,1.15);
    \draw[->] (\c+0.12,1.5)--(\c+0.12,1.22) node[midway,right,font=\scriptsize] {$z_\l$};
  }
  \draw[->] (0.15,1.75)--(0.6,1.75) node[midway,above,font=\scriptsize] {$z_1{+}z_2$};
  \node at (-0.3,0.8) {$x$};
  \node[font=\scriptsize] at (1.15,-0.45) {$\bigl((z_1,x),(z_2,x)\bigr)\mapsto(z_1{+}z_2,x)$};
  \node at (1.15,-1.15) {(c)};
\end{scope}
\end{tikzpicture}
\caption{Network terms for one qutrit. (a) A one-port: its through variable $z$ flows through the port, and its across variable $x$ is measured between the terminals. (b) The phase plane $\mathbb Z_3^2$. A stabilizer state is uniform on a line: the column $x=0$ is a short circuit, the row $z=0$ an open circuit, and the diagonals $z=x$ and $z=2x$ are resistors. The circled origin is the dead point. (c) Two one-ports in parallel share $x$ and add $z$. This is the junction $\circ$ of the main text.}
\label{fig:network}
\end{figure}

This section reviews the network terms used in the main text and states the dictionary between qutrit stabilizer circuits and networks. We follow the systems-theoretic presentation in~\cite{SE71,S77}, which grew out of the linear-graph treatment of electrical networks~\cite{SR61}. The proofs do not use this section. \Cref{fig:network} in the main text illustrates the terms.

A network is a set of components joined at nodes. Every port of a component, that is every pair of terminals through which it connects to the rest of the network, carries two variables. The \emph{across variable} is measured between the two terminals: a voltage in an electrical network, a velocity difference in a mechanical one, a pressure difference in a hydraulic one. The \emph{through variable} is measured through the port: a current, a force, a volume flow. Two laws tie the components together. The through variables entering any node sum to zero, which is Kirchhoff's current law. The across variables around any closed loop also sum to zero, which is Kirchhoff's voltage law. Equivalently, every across variable is the difference of two node potentials. Each component adds a \emph{constitutive relation} between its own variables. The behavior of the network is the set of values of all variables that satisfy both the Kirchhoff laws and the constitutive relations.

A one-port is a component with a single port. It is described by the set of pairs (through, across) that it allows, its \emph{operating points}. For an ideal linear one-port this set is a line in the plane of operating points. A voltage source fixes the across variable, a current source fixes the through variable, a short circuit has zero across variable, an open circuit has zero through variable, and a resistor has across variable proportional to through variable. Network theory also uses two degenerate one-ports: the \emph{nullator}, which allows only the operating point where both variables vanish, and the \emph{norator}, which allows every operating point. We call the operating point where both variables vanish \emph{dead}.

Two one-ports connected \emph{in parallel} share their across variable, and their through variables add. Two one-ports connected \emph{in series} share their through variable, and their across variables add. Each rule is a Kirchhoff law at the node, or around the loop, that joins them. A two-port placed between a one-port and the rest of the network changes the operating point presented to the rest of the network. Writing an operating point as (through, across) $=(z,x)$, a shunt conductance $g$ acts as $(z,x)\mapsto(z+gx,x)$, a series resistance $r$ as $(z,x)\mapsto(z,x+rz)$, an ideal transformer of ratio $a$ as $(z,x)\mapsto(a^{-1}z,ax)$, and a gyrator as $(z,x)\mapsto(x,-z)$. The gyrator exchanges through and across variables, so it turns every one-port into its dual: a short into an open circuit, a voltage source into a current source. A current source in parallel and a voltage source in series shift $z$ and $x$ by constants. All four linear maps have determinant one, so they preserve the area form $z_1x_2-x_1z_2$ of the plane of operating points.

Every statement above is linear algebra, so each makes sense with variables in $\mathbb Z_3$ instead of the real numbers. Positivity of resistance and dissipation of power lose their meaning, but Kirchhoff's laws, the two kinds of connection and the two-ports keep theirs. Such networks, and the relations they define, are studied in~\cite{CKP,Kalra}. Over $\mathbb Z_3$ the two shears $(z,x)\mapsto(z+x,x)$ and $(z,x)\mapsto(z,x+z)$ generate the whole group $SL(2,\mathbb Z_3)$ of area-preserving linear maps, which has $24$ elements; in particular the gyrator is a product of four shears.

\paragraph{Kirchhoff's laws and stabilizer states.} Put one qutrit on each edge of a graph. Let the through variables $z_e$ obey Kirchhoff's current law, so that they form a flow, and the across variables $x_e$ obey Kirchhoff's voltage law, so that they form a tension. Tellegen's theorem states that $\sum_ez_ex_e=0$, which in an electrical network says that the total power delivered to the components vanishes~\cite{Tellegen}. The proof is linear algebra, since flows and tensions span orthogonal subspaces~\cite{SR61}, so it holds over $\mathbb Z_3$ as well. For qutrits the theorem has a direct meaning. Since $Z^zX^x=\omega^{zx}X^xZ^z$ for $X\ket j=\ket{j+1}$ and $Z\ket j=\omega^j\ket j$, the operator $\bigotimes_eZ^{z_e}$ of a flow commutes with the operator $\bigotimes_eX^{x_e}$ of a tension exactly because $\sum_ez_ex_e=0$. The operators of all flows and all tensions therefore generate a stabilizer group, that of a CSS stabilizer state, or of a code if one edge is left open as a port. Hence a Kirchhoff network is a stabilizer state, and this is the link that underlies the network picture of the main text.

A wire joining two ports makes them share their across variable and carry opposite through variables, since what flows in at one end flows out at the other. The maximally entangled state $\ket\Phi$ of two registers is such a wire: its Wigner function is uniform on the pairs $((-z,x),(z,x))$. Projecting two registers onto $\ket\Phi$ joins them by a wire. Teleportation joins the input in this way to one end of a second copy of $\ket\Phi$, so the input reappears at the other end. In the same way, the Choi state of an operation is the operation with a wire attached to its input (proof of \cref{lem:teleport}). These wires are the cups and caps of categorical quantum mechanics~\cite{AC04,CoeckeKissinger}, and teleportation of qubits and qudits has been modeled within the same graph-theoretic framework~\cite{SSS11,SSS17}.

\paragraph{The dictionary.} For one qutrit, regard a phase point $(z,x)\in\mathbb Z_3^2$ as an operating point, with through variable $z$ and across variable $x$. The plane $\mathbb Z_3^2$ has twelve lines. The four through the origin are the short $x=0$, the open circuit $z=0$, and the resistors $z=x$ and $z=2x$; the other eight are these elements with a source added. A stabilizer state has a Wigner function uniform on a line, so it is an ideal linear one-port. A Weyl operator $T_{(z_0,x_0)}$ adds a current source $z_0$ in parallel and a voltage source $x_0$ in series. A Clifford unitary acts on phase space by an affine map whose linear part lies in $SL(2,\mathbb Z_3)$~\cite{Gross}, so it is a composition of shunt and series elements and sources. The junction $\circ$ of the main text keeps $x$ and adds $z$, so it is a parallel connection (\cref{lem:relations}). A circuit of junctions and Cliffords is therefore a network of one-ports, two-ports and parallel connections, and~\eqref{eq:flow} sums over the consistent operating points of its leaves. In the analogy of the main text between passive and noncontextual components, only the sign of the weights counts. A source shifts every operating point by the same constant while keeping the weights nonnegative, so it is passive in this sense.

\section{Cost, sampling hardness and related work}\label[supsec]{sup:distill}

This section collects remarks on the number of copies the protocol of \cref{thm:universal} consumes, whose proof is in \methodsref, and on the hardness of sampling from circuits of noncontextual operations.

\begin{remark}[Cost]\label{rem:cost2}
With $\mathcal N$, $\mathcal M_1$, $\mathcal M_2$ and $\Ou_\tau$ teleported by \cref{lem:teleport}, a round of the amplifier succeeds with probability proportional to the denominator $Q(\nu)$ of~\eqref{eq:amplify2}. Since $Q(\nu)\,\nu'/\nu=(d+1)\bigl(2d-(d-1)\nu\bigr)\ge(d+1)^2$, the success probabilities telescope, and $k$ rounds consume on average at most $c_d^{\,k}\nu_k/\nu_0$ reduced qudits per output, with $c_d$ depending only on $d$. Each pair reduction multiplies the weight at the dead point by $(d-1)^2$, which gives a factor polynomial in $D=d^n$. Since $\nu'\ge(1+\tfrac1{2d})\nu$ for $\nu\le\tfrac12$, and $1-\nu'$ is quadratic in $1-\nu$ near $\nu=1$, the number of rounds needed to reach $1-\nu\le\delta'$ grows logarithmically in $1/\nu_0$ and doubly logarithmically in $1/\delta'$. The transducer turns $1-\alpha=(1-\nu)/2$ into an infidelity of at most $(d^m-1)(1-\alpha)$ with a pure $m$-qudit target (\cref{lem:twoport}(c)), so $\delta'=2\delta/(d^m-1)$ suffices for infidelity $\delta$. The number of copies is therefore polynomial in $1/|W_\rho(u_0)|$, in $\log(1/\delta)$ and, for fixed $d$, in $D$.
\end{remark}

\begin{remark}[Sampling hardness]\label{rem:hardness}
Fix an odd prime $d$ and a Wigner-negative state $\rho$. Suppose that a classical randomized algorithm samples, in time polynomial in the size of the circuit, from the output distribution of every circuit of noncontextual operations on copies of $\rho$, up to multiplicative error $c<\sqrt2$ on each outcome. Then the polynomial hierarchy collapses to its third level. The argument is that of Bremner, Jozsa and Shepherd~\cite{BJS}. By \cref{thm:universal} and \cref{rem:cost2}, circuits of noncontextual operations on copies of $\rho$ prepare copies of $\ket{M_0}$ within trace distance $\delta$ from a number of copies polynomial in $\log(1/\delta)$. These preparations postselect on heralded events of probability at least $2^{-\mathrm{poly}(\log(1/\delta))}$. The circuits then apply the Clifford gates and $M$, a universal gate set with algebraic entries, with error at most $\delta$ per gate. Postselected circuits of such a gate set decide every language in $\mathsf{PostBQP}=\mathsf{PP}$, with gate errors $\delta=2^{-\mathrm{poly}(n)}$ sufficing, since the circuits of Hadamard and Toffoli gates that define $\mathsf{PostBQP}$ postselect on events of probability at least $2^{-\mathrm{poly}(n)}$~\cite{Aaronson05,Kuperberg}. All postselections, those of the preparation included, act on recorded outcomes of one circuit of noncontextual operations. A sampler with multiplicative error $c<\sqrt2$ for that circuit would therefore give $\mathsf{PP}\subseteq\mathsf{PostBPP}\subseteq\mathsf{BPP}^{\mathsf{NP}}$, and by Toda's theorem the hierarchy would collapse to its third level~\cite{BJS}. For Wigner-positive $\rho$, by contrast, the simulation of \methodsref\ samples exactly. The statement concerns multiplicative error; whether additive-error sampling is also hard is a separate question.
\end{remark}

\begin{remark}[Related work]\label{rem:li}
Recent work studies distillation yields of random mixed states under completely positive Wigner-preserving operations~\cite{Li}. Channels that act jointly on a growing number of copies would, if implemented by \cref{lem:teleport}, need ancillas of growing size, which our model does not provide.
\end{remark}

\section{Proof of the activation proposition}\label[supsec]{sup:activation}

A circuit of junctions and Cliffords defines a relation $R$ from the phase points of its leaves to the phase point of its output, and its unnormalized output is a sum over consistent operating points of the leaves,
\begin{equation}\label{eq:flow}
W_{\mathrm{out}}(v)\,Q=\sum_{(u_1,\dots,u_n)\in R^{-1}(v)}\ \prod_iW_i(u_i),\qquad Q=\sum_{(u_1,\dots,u_n)\in R^{-1}(\mathcal P)}\ \prod_iW_i(u_i),
\end{equation}
where $\mathcal P=\mathbb Z_3^2$ is phase space and $Q$ is the probability that every junction succeeds. With stabilizer ancillas both sums vanish, because the postselections are incompatible (\cref{lem:charge}). The ancillas of the round are stabilizer states with leaks of order $s$ and $s^2$. At order $s^2$, the weight at the dead point is a sum of terms. Each term is the violation of one copy, in the sense of Howard et al.~\cite{HWVE}, conditioned on stabilizer events on the other three (\cref{lem:leaks}).

The round is a filter in the sense of~\eqref{eq:amplify}. No choice of parts of total leak order below two is consistent, fifteen choices of total order two are, and in four of them the output port is dead (\cref{lem:charge,lem:leaks} below). For four copies of $\rho_\epsilon$ and $s\to0$ this gives
\begin{equation}\label{eq:f0}
\nu_{\mathrm{out}}=\frac{\nu}{\Lambda},\qquad\text{equivalently}\qquad f_0(\epsilon)-\epsilon=\Bigl(\frac1{\Lambda}-1\Bigr)\Bigl(\epsilon-\frac34\Bigr),\qquad \Lambda=\frac{207\epsilon^2-410\epsilon+447}{128\,(3-\epsilon)}.
\end{equation}
The normalized success probability $\Lambda$ of~\eqref{eq:amplify} is the success probability $Q_2$ at order $s^2$ divided by the factor $\tfrac{64}{135}L^3$ that multiplies the dead-point weight $a$ in $Y_2$ (Step~5), so postselection divides the violation by $\Lambda$. At the facet $\Lambda=455/512$, so $\nu$ grows by the factor $512/455$. The normalized success probability $\Lambda$ is below $1$ exactly on $(0.2816,1.0807)$, so the gain falls to $1$ at $\epsilon=0.2816$, below the Golay threshold $0.38715$~\cite{Golay} (\cref{fig:round}(b)). The proof below keeps track of $s>0$. Away from the facet, the leading term of the round dominates the remainders. So for every $\epsilon_0<3/4$, a small enough $s$ makes every round on $[0.38,\epsilon_0]$ increase the violation, and finitely many rounds reach the Golay region.

For $\rho=\rs$ neither the copies of $\rho$ nor the ancillas suffice on their own, since stabilizer protocols keep Wigner-positive states Wigner-positive~\cite{VFGE} and keep $\rs$ inside $\cC_1$~\cite{dSZ} (\cref{lem:closure,lem:dip}). For fixed $s$ the map $f_s$ has a repelling fixed point $\epsilon^\ast(s)<3/4$, so fixed ancillas stop short of the facet, and $s$ must shrink as $W_\rho(u_0)\to0$.

The proof has six steps. \emph{Step~1} (\cref{lem:relations}) turns a circuit of junctions and Cliffords into a relation on phase space. \emph{Step~2} defines the ancillas and the round. \emph{Step~3} (\cref{lem:normalform}) writes the round as a single affine relation between its nine inputs and its output. \emph{Step~4} (\cref{lem:charge,lem:leaks}) shows that only choices of parts of total leak order at least two are consistent and computes the fifteen of order two, which contribute at order $s^2$. \emph{Step~5} evaluates them on the Strange line, which gives the limit map $f_0$. \emph{Step~6} bounds the higher orders in $s$ and concludes.

\paragraph{Proof of \cref{prop:activation}.} Write $v=(z,x)$ for a phase point. Every Hermitian $X$ is $X=\sum_vW_X(v)A_v$, with $W_X(v)=\Tr(A_vX)/3$ and $\Tr X=\sum_vW_X(v)$. By~\eqref{eq:reduction} it suffices to activate $\rho_{\epsilon_0}$ for every $\epsilon_0<3/4$, and it suffices to bring $\epsilon$ below $0.38$, after which the Golay code finishes (threshold $0.38715$~\cite{Golay}). Uniform random choices among Cliffords, such as the Strange twirl, are stabilizer operations, implemented with stabilizer ancillas, measurement and postselection.

\paragraph{Step 1: circuits are relations.}

\begin{lemma}[Circuits are relations]\label{lem:relations}
(a) For a Clifford $U$ there is an affine symplectic map $g$ of $\mathcal P$ with $UA_vU^\dagger=A_{g(v)}$, so $W_{UXU^\dagger}(g(v))=W_X(v)$~\cite{Gross}. (b) $\bra kA_{(z,x)}\ket j=\delta_{k,2x-j}\,\omega^{z(k-j)}$. Hence $A_{(z_1,x_1)}\circ A_{(z_2,x_2)}=\delta_{x_1x_2}A_{(z_1+z_2,x_1)}$, and for Hermitian $\alpha,\beta$
\begin{equation}\label{eq:conv}
W_{\alpha\circ\beta}(z,x)=\sum_{j\in\mathbb Z_3}W_\alpha(z-j,x)\,W_\beta(j,x).
\end{equation}
(c) Consequently, for a circuit of Cliffords and junctions $\circ$ with leaves $X_1,\dots,X_n$, the unnormalized output is the push-forward of $W_{X_1}\cdots W_{X_n}$ along the composed relation $R$, which is~\eqref{eq:flow}.
\end{lemma}

\begin{proof}
Part (a) is standard~\cite{Gross}. (b) $T_{(z,x)}^\dagger\ket j=\omega^{-z(j-x/2)}\ket{j-x}$, $A_0\ket{j-x}=\ket{x-j}$ and $T_{(z,x)}\ket{x-j}=\omega^{z(3x/2-j)}\ket{2x-j}$, so $A_{(z,x)}\ket j=\omega^{2z(x-j)}\ket{2x-j}$, and $2(x-j)=k-j$ for $k=2x-j$. The entrywise product of two such matrices vanishes unless $x_1=x_2$ (they are supported on the anti-diagonals $k+j=2x_i$, and $2$ is invertible), and then the phases add. Expanding $\alpha$ and $\beta$ in phase-point operators gives~\eqref{eq:conv}, which is the push-forward along the relation $\bigl((z_1,x),(z_2,x)\bigr)\mapsto(z_1+z_2,x)$; by (a) a Clifford is the push-forward along the graph of $g$. Push-forwards compose, which gives (c).
\end{proof}

So the unnormalized Wigner function of the output is a polynomial in the leaf Wigner values with nonnegative coefficients. The leaf $\rho_\epsilon$ has $W=\tfrac49(\epsilon-\tfrac34)$ at the origin and $W=\tfrac16-\tfrac\epsilon{18}$ elsewhere.

\paragraph{Step 2: the ancillas and the round.} \emph{Ancillas.} For $a,b\ge0$ with $a+b<1$ let $F(a,b)$ be the unit-trace Hermitian operator with Wigner function $(1-a-b)/3$ on the column $x=0$, $a$ at $(2,1)$, $b$ at $(1,2)$, and $0$ at the remaining four points. Its matrix is given in~\eqref{eq:helpers}. The operator $F(a,b)$ is Wigner-positive, and it is a state if and only if its principal minors are nonnegative, that is, $a(1-a-b)\ge b^2$, $b(1-a-b)\ge a^2$ and $\det F=ab(1-a-b)-a^3-b^3\ge0$, since the remaining minor, on $\{1,2\}$, is $ab\ge0$. Let $\gamma=5/4$. For $0<u\le16/125$ the states $F(u,\gamma u^2)$ and $F(\gamma u^2,u)$ are positive definite. Indeed, for $F(u,\gamma u^2)$ the three conditions, divided by $u$, $u^2$ and $u^3$ respectively, become $1-u-\gamma u^2-\gamma^2u^3>0$, $\gamma-1-\gamma u-\gamma^2u^2>0$ and $\gamma-1-\gamma u-\gamma^2u^2-\gamma^3u^3>0$. Each left-hand side decreases for $u>0$ and is positive at $u=16/125$. Exchanging $a$ and $b$ exchanges the first two conditions and leaves the determinant unchanged, which covers $F(\gamma u^2,u)$. For $0<s\le1/25$ and $t=16/5$ put
\begin{equation}\label{eq:helpers}
\begin{gathered}F(a,b)=\begin{pmatrix}1-a-b&b\omega^2&a\omega^2\\ b\omega&a&0\\ a\omega&0&b\end{pmatrix},\\ h_0=F(s,\gamma s^2),\qquad h_1=C_1F(\gamma s^2,s)C_1^\dagger,\qquad h_2=C_2F(ts,\gamma t^2s^2)C_2^\dagger,\end{gathered}
\end{equation}
where $C_1=T_{(0,1)}$ and $C_2$ is the Clifford whose phase-space map is $(z,x)\mapsto(2z+x+1,\,2z+2)$. The largest leaks of $h_0$, $h_1$ and $h_2$ are $s$, $s$ and $ts\le16/125$, so all three are positive definite and Wigner-positive, with four exact Wigner zeros each; as $s\to0$ they tend to stabilizer states.

\emph{The tree.} With $r=\rho_\epsilon$, the tree is
\begin{equation}\label{eq:round}
T_0=\Bigl(\bigl((r\circ h_0)\circ(r\circ h_0)\bigr)\circ\bigl((r\circ h_1)\circ(r\circ h_1)\bigr)\Bigr)\circ h_2,
\end{equation}
where at each of the eight nodes the two inputs are first conjugated by Cliffords with the following phase-space maps (left input; right input), each of the form $(z,x)\mapsto(a_{11}z+a_{12}x+c_1,\,a_{21}z+a_{22}x+c_2)$:
\begin{center}\small
\begin{tabular}{lll}
node & left input & right input\\\hline
$r\circ h_0$ (both) & $(x,\,2z)$ & $(2z+2,\,2x+1)$\\
$(r\circ h_0)\circ(r\circ h_0)$ & $(x,\,2z+2x+2)$ & $(z+x+2,\,2z+2)$\\
$r\circ h_1$ (both) & $(2z,\,z+2x+2)$ & $(z+2,\,x+2)$\\
$(r\circ h_1)\circ(r\circ h_1)$ & $(x,\,2z+2x+2)$ & $(2z+2x,\,2z+x+1)$\\
$(\cdot)\circ(\cdot)$, the two halves & $(z,\,x)$ & $(z+x+1,\,x+2)$\\
$(\cdot)\circ h_2$ & $(2z,\,z+2x+2)$ & $(z+x+2,\,z+2x)$
\end{tabular}
\end{center}
All of these maps are affine symplectic, and each can be checked by hand: a $2\times2$ matrix over $\mathbb Z_3$ is symplectic exactly when its determinant is $1$, and for instance $(x,\,2z)$ has linear part $\left(\begin{smallmatrix}0&1\\2&0\end{smallmatrix}\right)$, of determinant $-2\equiv1$. The constants $c_1,c_2$ are Weyl shifts. The output is then conjugated by the Clifford with phase-space map $(z,x)\mapsto(2z+2,\,2z+2x+2)$, which sends $v_0=(2,0)$ to the origin, and twirled over the $24$ Cliffords that fix $\ket S$. Let $X(\epsilon,s)$ be the unnormalized output of $T_0$, $Q=\Tr X$ (the joint probability that all eight junctions succeed) and $Y=W_X(v_0)$. By~\eqref{eq:reduction} the protocol maps $\rho_\epsilon$ to $\rho_{f_s(\epsilon)}$ with
\begin{equation}
f_s(\epsilon)=\tfrac34+\tfrac94\,Y/Q,\qquad f_s(\epsilon)-\epsilon=\frac{G}{4Q},\qquad G=9Y+(3-4\epsilon)Q.
\end{equation}

\paragraph{Step 3: the round as one affine relation.} By \cref{lem:relations}, a node whose inputs are first moved by $g_L$ and $g_R$ accepts a left input $p$ and a right input $q$ exactly when $g_L(p)$ and $g_R(q)$ have the same across variable, and then outputs $(g_L(p)_z+g_R(q)_z,\ g_L(p)_x)$. With $p=(z,x)$ and $q=(\zeta,\xi)$ the table gives (arithmetic mod $3$):
\begin{center}\small
\begin{tabular}{lll}
node & consistent iff & output\\\hline
$r\circ h_0$ & $\xi=z+1$ & $(x+2\zeta+2,\ 2z)$\\
$r\circ h_1$ & $\xi=z-x$ & $(2z+\zeta+2,\ z-x+2)$\\
$h_0$ half & $\zeta=z+x$ & $(x+\zeta+\xi+2,\ 2\zeta+2)$\\
$h_1$ half & $2z+2x+2=2\zeta+\xi+1$ & $(x+2\zeta+2\xi,\ 2\zeta+\xi+1)$\\
joining node & $x=\xi+2$ & $(z+\zeta+\xi+1,\ x)$\\
$h_2$ node & $z+2x+2=\zeta+2\xi$ & $(2z+\zeta+\xi+2,\ z+2x+2)$
\end{tabular}
\end{center}
Label the copies $u_c=(z_c,x_c)$, $c=0,\dots,3$ (copies $0,1$ under $h_0$, copies $2,3$ under $h_1$), the arm ancillas' points $v_c=(\zeta_c,\xi_c)$, and the point of $h_2$ as $v_4=(\zeta_4,\xi_4)$, and put $\kappa_c=z_c-x_c$ for $c=2,3$.

\begin{lemma}[The round is one affine relation]\label{lem:normalform}
A configuration of the nine leaves is consistent if and only if, for some $\mu\in\mathbb Z_3$,
\[
\begin{gathered}
\xi_0=z_0+1,\quad \xi_1=z_1+1,\quad \xi_2=\kappa_2,\quad \xi_3=\kappa_3,\\
x_0=2\mu+\zeta_0+z_0,\quad x_1=2\mu+\zeta_1,\quad x_2=\mu+\zeta_2,\quad x_3=\mu+\zeta_3+\kappa_3,\qquad \zeta_4+2\xi_4=\chi,
\end{gathered}
\]
with the \emph{charge} $\chi=2z_0+2z_1+\kappa_2+\kappa_3$. The output of a consistent configuration, after the final Clifford, is $(\mu+\xi_4+1,\ \mu+2\zeta_4+2\xi_4+1)$. The free data $(z_0,z_1,\kappa_2,\kappa_3,\zeta_0,\dots,\zeta_3,\mu,\xi_4)$ range over $\mathbb Z_3^{10}$.
\end{lemma}

\begin{proof}
Substitute node by node. The arms give $\xi_c=z_c+1$ with output $(x_c+2\zeta_c+2,\ 2z_c)$ for $c=0,1$, and $\xi_c=\kappa_c$ with output $(2z_c+\zeta_c+2,\ \kappa_c+2)$ for $c=2,3$. The $h_0$ half then requires $x_0=x_1+2\zeta_1+\zeta_0+z_0$ and outputs $(2z_0+2z_1+x_1+2\zeta_1+1,\ \mu)$ with $\mu:=2x_1+\zeta_1$, the across variable of its output. The $h_1$ half requires $x_2=x_3+2\zeta_3+\zeta_2+2\kappa_3$ (using $z_2+2\kappa_2=x_2$ and $z_3=x_3+\kappa_3$) and outputs a point with across variable $x_3+2\zeta_3+2\kappa_3+1$. The joining node requires $\mu=x_3+2\zeta_3+2\kappa_3$ and outputs $(\chi+\mu+1,\ \mu)$, since $x_1+2\zeta_1=2\mu$. At the $h_2$ node the left across variable is $(\chi+\mu+1)+2\mu+2=\chi$, so the condition is $\zeta_4+2\xi_4=\chi$, and the final Clifford gives the stated output. Solving these equations for $x_1,x_0,x_3,x_2$ in turn gives the normal form. The nine leaves have $18$ coordinates. Each of the eight nodes imposes one equation, which we solve for a different variable with coefficient one. The ten remaining coordinates therefore parametrize the consistent configurations, with $\mu$ standing in for $x_1$.
\end{proof}

\paragraph{Step 4: leaks.} Each ancilla is the sum of an \emph{ideal component}, uniform on a line with total weight $1-s-\gamma s^2$ (for $h_2$, $1-ts-\gamma t^2s^2$), and two leaks, of order $1$ and $2$ in $s$. We call the ideal component and the two leaks the \emph{parts} of an ancilla, of orders $0$, $1$ and $2$. In detail, $h_0$ has its ideal component on the column $\xi=0$ and leaks $s$ at $(2,1)$ and $\gamma s^2$ at $(1,2)$; $h_1$ has its ideal component on $\xi=1$ and leaks $s$ at $(1,0)$ and $\gamma s^2$ at $(2,2)$; $h_2$ has its ideal component on $\{(\xi+2,\xi)\}$ and leaks $ts$ at $(0,0)$ and $\gamma t^2s^2$ at $(2,1)$. For the copies define the lines $L_c=\{z=2\}$, $M_c=\{z=0\}$ and $B_c=\{z=1\}$ for $c=0,1$, and $L_c=\{z-x=1\}$, $M_c=\{z=x\}$ and $B_c=\{z-x=2\}$ for $c=2,3$. By \cref{lem:normalform}, the part used by arm ancilla $c$ fixes the line of copy $c$. Indeed, the equation for $\xi_c$ ties the across variable of the ancilla to $z_c$ ($c=0,1$) or $\kappa_c$ ($c=2,3$), and each part has a fixed across variable. The ideal component selects $L_c$, the order-$1$ leak the line $M_c$ through the origin, and the order-$2$ leak $B_c$. If the arm ancilla uses a part of order $o_c$, the copy's contribution to the charge ($2z_c$ for $c=0,1$, $\kappa_c$ for $c=2,3$) is $1-o_c$, and on a part of order $o_4$ of $h_2$ one has $\zeta_4+2\xi_4=2+o_4$.

\begin{lemma}[Charge]\label{lem:charge}
Choose a part for each of the five ancillas, of orders $o_0,\dots,o_4$. Consistent configurations exist if and only if $o_0+\dots+o_4\equiv2\pmod3$. Then $\mu$ is free, $\zeta_c$ is free for each arm on its ideal component, and $\xi_4$ is free if $h_2$ is on its ideal component.
\end{lemma}

\begin{proof}
The parts fix $\chi=4-\sum_{c\le3}o_c$ and $\zeta_4+2\xi_4=2+o_4$. Given the parts, the first eight equations of \cref{lem:normalform} determine the remaining copy coordinates for every $\mu$ and every allowed $\zeta_c$, so the only remaining constraint is the last one, $\zeta_4+2\xi_4=\chi$, which becomes $2+o_4\equiv4-\sum_{c\le3}o_c$.
\end{proof}

To see which terms survive, give the four copies arbitrary Wigner functions $r_0,\dots,r_3$, and put $w_c=r_c(0)$ for the weight of copy $c$ at the dead point. For a line $\ell$ write $r_c(\ell)=\sum_{v\in\ell}r_c(v)$. We use the same letter for a line and for the weight of $r_c$ on it, so that $L_c=r_c(L_c)$, $M_c=r_c(M_c)$ and $B_c=r_c(B_c)$, and we put $\bar L_c=\prod_{c'\ne c}L_{c'}$.

\begin{lemma}[Leak expansion]\label{lem:leaks}
The terms of order $s^0$ and $s^1$ vanish, and at order $s^2$ exactly fifteen choices of parts contribute:
\begin{align*}
Y_2&=\tfrac{16}{135}\textstyle\sum_c w_c\bar L_c,\\
Q_2&=\tfrac{16}{135}\textstyle\sum_c M_c\bar L_c+\tfrac{64}{135}\prod_cL_c+\tfrac5{108}\sum_cB_c\bar L_c+\tfrac19\sum_{c<c'}K_{cc'}\prod_{e\ne c,c'}L_e.
\end{align*}
Here $K_{cc'}=\sum_{n\in\mathbb Z_3}r_c(y_c(n))\,r_{c'}(y_{c'}(n))$ with $y_0(n)=y_1(n)=(0,2n)$ and $y_2(n)=y_3(n)=(n,n)$, a coincidence sum over the lines $M_c$, $M_{c'}$ that pairs their points and pairs the origin of one line with the origin of the other.
\end{lemma}

\begin{proof}
A choice of parts of total order $N$ contributes $s^N$ times a polynomial in $s$, and by \cref{lem:charge} only $N\in\{2,5,8\}$ occur. So the orders $s^0$ and $s^1$ vanish, and the order $s^2$ is the sum over the choices with $N=2$, in which every ideal component has weight $1/3$ per point. We first record what each part does for fixed $\mu$, and then list the choices.

\emph{The arms.} An arm on its ideal component contributes $L_c/3$, since as $\zeta_c$ runs over $\mathbb Z_3$ the copy runs once over $L_c$, with ancilla weight $1/3$ at each point. An arm on a leak of order $o$ puts its copy at a fixed point $u_c^{(o)}(\mu)$; by \cref{lem:normalform},
\[
\begin{gathered}
u^{(1)}_0(\mu)=u^{(1)}_1(\mu)=(0,2\mu+2),\qquad u^{(1)}_2(\mu)=u^{(1)}_3(\mu)=(\mu+1,\mu+1),\\
u^{(2)}_0=(1,2\mu+2),\quad u^{(2)}_1=(1,2\mu+1),\quad u^{(2)}_2=(\mu+1,\mu+2),\quad u^{(2)}_3=(\mu,\mu+1).
\end{gathered}
\]
As $\mu$ runs over $\mathbb Z_3$, $u_c^{(1)}$ runs over $M_c$ and $u_c^{(2)}$ over $B_c$, and $u_c^{(1)}(2)=(0,0)$ for all four copies.

\emph{The ancilla $h_2$.} On its ideal component, $h_2$ sends the output over the line $z-x=2$, which misses the origin. Its order-$1$ leak gives the output $(\mu+1,\mu+1)$, which is the origin exactly for $\mu=2$, and its order-$2$ leak gives $(\mu+2,\mu+1)$, which is never the origin.

\emph{The fifteen choices.} The choices with $N=2$ are the following.
\begin{enumerate}[label=(\roman*),leftmargin=*,itemsep=1pt]
\item An order-$1$ leak in $h_2$ and in one arm $c$ (four choices). These are the only choices with a dead output, which occurs at $\mu=2$, when copy $c$ sits at its origin. This gives $Y_2=\tfrac t{27}\sum_cw_c\bar L_c$, with $t/27=16/135$, and summing over $\mu$ gives $\tfrac{16}{135}\sum_cM_c\bar L_c$ in $Q_2$.
\item An order-$2$ leak in $h_2$, with every arm on its ideal component (one choice). Summing over $\mu$ gives $3\cdot\gamma t^2\prod_c(L_c/3)=\tfrac{64}{135}\prod_cL_c$.
\item An order-$2$ leak in arm $c$, with $h_2$ on its ideal component (four choices). This gives $\gamma\,\bar L_c\,B_c/27=\tfrac5{108}B_c\bar L_c$.
\item Order-$1$ leaks in two arms $c<c'$, with $h_2$ on its ideal component (six choices). This gives $\tfrac19\prod_{e\ne c,c'}L_e\sum_\mu r_c(u_c^{(1)}(\mu))\,r_{c'}(u_{c'}^{(1)}(\mu))$, which is the coincidence sum with $n=\mu+1$.
\end{enumerate}
That is $4+1+4+6=15$ choices.
\end{proof}

\paragraph{Step 5: the Strange line.} On $\rho_\epsilon$, write $a=\tfrac49(\epsilon-\tfrac34)$ and $b=\tfrac{3-\epsilon}{18}$ for the values of $W$ at the origin and elsewhere. All four copies are equal, so $w_c=a$, and we drop the index $c$. Then $M=a+2b=\epsilon/3$, $L=B=3b=(3-\epsilon)/6$, $K=a^2+2b^2$, and
\begin{equation}
Y_2=\tfrac{64}{135}\,aL^3,\qquad Q_2=\tfrac{64}{135}\,L^3\Lambda,\qquad \Lambda=M+\tfrac{89}{64}L+\tfrac{45}{32}\,\frac KL=\frac{207\epsilon^2-410\epsilon+447}{128(3-\epsilon)}.
\end{equation}
Since $3-4\epsilon=-9a$, one has $G=9(Y-aQ)$. At order $s^2$ this is $9(Y_2-aQ_2)=(4\epsilon-3)\tfrac{64}{135}L^3(1-\Lambda)$, with $1-\Lambda=3(69\epsilon^2-94\epsilon+21)/(128(\epsilon-3))$, so
\begin{equation}
\begin{gathered}G=s^2\bigl[(4\epsilon-3)\,g_2(\epsilon)+s\,G_r(\epsilon,s)\bigr],\qquad Q=s^2\bigl[Q_2(\epsilon)+s\,Q_r(\epsilon,s)\bigr],\\ g_2=\tfrac{64}{135}L^3(1-\Lambda)=-\frac{(\epsilon-3)^2(69\epsilon^2-94\epsilon+21)}{19440},\end{gathered}
\end{equation}
where $G_r$ and $Q_r$ collect the terms of order $s^3$ and higher. In the limit $s\to0$, $f_0=\tfrac34+\tfrac94Y_2/Q_2=\tfrac34+\tfrac94a/\Lambda$ is the map~\eqref{eq:f0}: the slope at the facet is $1/\Lambda(3/4)=512/455>1$, and $f_0(\epsilon)<\epsilon$ on $(0.2816,3/4)$.

\paragraph{Step 6: bounds and conclusion.} It remains to show that the remainders $G_r$ and $Q_r$ do not spoil this gain for small $s>0$. We need three bounds on $I=[0.38,3/4]$: a lower bound on the leading coefficient $g_2$, bounds on $Q_2$, and upper bounds on $|G_r|$ and $|Q_r|$.

\emph{(1) The leading coefficient.} $g_2\ge g_\ast=1/600$ on $I$. Indeed $g_2'=(3-\epsilon)p(\epsilon)/1620$ with $p=23\epsilon^2-58\epsilon+27$. The quadratic $p$ decreases on $I$ and changes sign once there, so $g_2$ is smallest at an endpoint: $g_2(0.38)=204061451/121500000000>1/600$ and $g_2(3/4)=57/20480$.

\emph{(2) The normalization.} $Q_2=(3-\epsilon)^2(207\epsilon^2-410\epsilon+447)/58320$ decreases on $I$, so $\tfrac{91}{4096}=Q_2(3/4)\le Q_2\le Q_2(0.38)<0.0378$ there.

\emph{(3) The remainders.} Write $\|W\|_1=\sum_v|W(v)|$ and $\lambda(r)=\max_\ell\sum_{v\in\ell}|r(v)|$ over the twelve lines. By~\eqref{eq:conv}, $\|\alpha\circ\beta\|_1\le\sum_x\|\alpha_x\|_1\|\beta_x\|_1$, where $\alpha_x$ is the column $x$; a Clifford permutes phase space and maps columns to lines. Hence, if we replace the five ancillas by arbitrary real functions $\beta_0,\dots,\beta_4$, the output of the round has $\|R(\beta_0,\dots,\beta_4)\|_1\le\lambda(r)^4\prod_i\|\beta_i\|_1$. Each arm node contributes at most $\lambda(r)\|\beta_c\|_1$, since after the Cliffords the columns of $r$ lie on lines; each other node contributes at most the product of its inputs' norms. On the Strange line $\lambda=2b+\max(b,|a|)\le41/90$ on $I$. Each ancilla is a polynomial $h_i^{(0)}+sh_i^{(1)}+s^2h_i^{(2)}$ whose pieces have norms $1,2,\tfrac52$ (for $h_0,h_1$) and $1,\tfrac{32}5,\tfrac{128}5$ (for $h_2$). By multilinearity the output is $\sum_{o\in\{0,1,2\}^5}s^{|o|}R_o$ with $\|R_o\|_1\le\lambda^4\prod_i\|h_i^{(o_i)}\|_1$, and by \cref{lem:leaks} only $|o|\ge3$ enters $G_r$ and $Q_r$. So $s^3|Q_r|\le\lambda^4[P(s)]_{\ge3}$, where $P(s)=(1+2s+\tfrac52s^2)^4(1+\tfrac{32}5s+\tfrac{128}5s^2)$ and $[\cdot]_{\ge3}$ keeps the powers $s^{\ge3}$. The coefficients of $P$ are $p_3=\tfrac{2572}5$, $p_4=\tfrac{16327}{10}$ and $P(1)<30198$, so for $0<s\le1/1000$, $[P(s)]_{\ge3}\le517\,s^3$. Since $G=9\bigl(W_X(v_0)-a\sum_vW_X(v)\bigr)$ and $|W_X(v_0)-a\sum_vW_X(v)|\le(1-a)\|W_X\|_1$ for $a\le0$, with $1-a\le\tfrac{262}{225}$ on $I$, this gives
\[
|Q_r|<22.3,\qquad |G_r|<234\qquad\text{on }I\times(0,1/1000].
\]

\emph{Conclusion.} Let $w=W_\rho(u_0)<0$ at any negative point $u_0$, moved to the origin in~\eqref{eq:reduction}, and $\epsilon_0=\tfrac34+\tfrac94w$; if $\epsilon_0<0.38$ the Golay code finishes at once. Otherwise take
\[
0<s\le\min\bigl\{1/2100,\ |w|/32000\bigr\}.
\]
For $\epsilon\in[0.38,\epsilon_0]$ one has $|a(\epsilon)|\ge|w|$, so $s|G_r|\le234|w|/32000<\tfrac92|a|g_\ast$ and $G\le-\tfrac92|a|g_\ast s^2$; also $s\cdot22.3<\tfrac12Q_2(3/4)$, so $\tfrac{91}{8192}s^2\le Q<0.049\,s^2$ and every round succeeds with positive probability. With $\Delta=3/4-\epsilon$ and $9|a|=4\Delta$,
\begin{equation}
f_s(\epsilon)-\epsilon=\frac G{4Q}\le-\kappa\,\Delta,\qquad\kappa=\frac{g_\ast}{2\cdot0.049}=\frac1{58.8}.
\end{equation}
So $\Delta$ grows by the factor $1+\kappa$ each round, and $\epsilon<0.38$ after at most $1+\ln(0.37/\Delta_0)/\ln(1+\kappa)$ rounds, $\Delta_0=\tfrac94|w|$; then the Golay code finishes. This proves (i), with $s$ depending on $\rho$ only through $w$, and (ii) follows because the states of (ii) have $w\in[-1/15,0)$. $\square$

In the language of \cref{sup:networks} the proof can be viewed as follows. Each junction is a parallel connection and each Clifford a two-port, so the round is a network (\cref{lem:relations}). With every ancilla a stabilizer state, the four arms hold the across variable at the top node at $\chi=1$, while $h_2$ holds it at $2$. Two ideal voltage sources of different voltage, connected in parallel, have no consistent operating point, so the round always fails. A leak acts like a small internal conductance in a source and lets its voltage shift. A leak of order $o$ in an arm lowers $\chi$ by $o$, and one in $h_2$ raises the across variable that $h_2$ holds by $o$, so consistency needs leaks of total order $2$ modulo $3$ (\cref{lem:charge}). Of the repairs of total order $2$, only one reaches the dead output: an order-$1$ leak in $h_2$ together with an order-$1$ leak in a single arm, with the copy of that arm at its own dead point. So at leading order the dead output receives only the weight of a single copy at its own dead point, which is the filter of the main text. The analogy is not literal: because of its Fourier gates, the round does not conserve total current as linear electrical networks do~\cite{CKP,Kalra}.

\section{Traps and the structure of the undistillable set}\label[supsec]{sup:traps}

The main text draws three consequences for the stabilizer model: the Strange-line states with $3/5\le\epsilon<3/4$ are undistillable, the undistillable states form neither a convex set nor one closed under tensor products, and the Wigner-positive states form a maximal trap. This section gives the definitions and proofs. The known proofs that a state is undistillable exhibit a set of states that contains it, is closed under stabilizer protocols and stays away from the pure non-stabilizer states. We call such a set a trap. \Cref{lem:union} shows that the undistillable states are exactly the states in traps, so that questions about the undistillable set become questions about traps.

\begin{definition}
A \emph{trap} is a family $\mathcal T=(\mathcal T_n)_{n\ge0}$ of closed convex sets of $n$-qudit states that contains the stabilizer states, is closed under tensor products and under the normalized output of every successful branch of a stabilizer protocol, and contains no pure non-stabilizer state.
\end{definition}

Every state in a trap is undistillable~\cite{CB10,VFGE}. Indeed, a trap is closed, contains no pure non-stabilizer state and contains every output of a stabilizer protocol on its states. The fidelity of these outputs with any fixed pure non-stabilizer state therefore stays bounded away from one.

The Wigner-positive states $\cW$ form a trap~\cite{VFGE}. Other constructions of undistillable states appear in~\cite{KEK,Luo}. The sets $\cC$ of~\cite{dSZ} come from a two-copy test, which sends $\rho\otimes\rho$ through $B\ket{j,k}=\ket{(j+k)/2,(j-k)/2}$ and asks that
\begin{equation}
M_v(\rho)=D^{-1}\Tr_2\bigl[(\Id\otimes A_v)B(\rho\otimes\rho)B^\dagger\bigr]\succeq0\quad\text{for all }v;
\end{equation}
$\cC_n$ is the convex hull of the $n$-qudit states that pass, and $\cC$ is a trap~\cite{dSZ}. For qutrits, $\rs$ attains the bound $3/5$ on the Strange fidelity of $\cC_1$~\cite{dSZ}. Since $\cC_1$ is convex and contains $\rs=\rho_{3/5}$ and $\Id/3$, it contains every $\rho_\epsilon$ with $3/5\le\epsilon\le1$, and these states are undistillable although they are contextual for $\epsilon<3/4$. We prove these facts in \cref{sup:twocopy}.

\begin{lemma}[The undistillable set is a union of traps]\label{lem:union}
For an undistillable $\rho$, the closed convex hulls of all successful outputs of stabilizer protocols on $\rho^{\otimes k}$, $k\ge0$, form the smallest trap containing $\rho$. Hence the set $\cU$ of undistillable states is the union of all traps. Moreover, $\cU$ is convex if and only if it is closed under tensor products, if and only if there are no undistillable $\rho,\rho'$ with $\rho\otimes\rho'$ distillable.
\end{lemma}

\paragraph{Proof of \cref{lem:union}.}
\emph{The smallest trap.} Let $\mathcal T^\rho_n$ be the closed convex hull of the normalized successful $n$-qudit outputs of stabilizer protocols on $\rho^{\otimes k}$, $k\ge0$. The family $\mathcal T^\rho$ contains the stabilizer states ($k=0$). A successful branch $\mathcal E$ applied to a mixture $\sum_iq_i\tau_i$ gives $\sum_iq_i\mathcal E(\tau_i)/\sum_jq_j\Tr\mathcal E(\tau_j)$, a convex combination of the normalized outputs on the $\tau_i$; for a limit $\tau$ of such mixtures with $\Tr\mathcal E(\tau)>0$, the normalized output is the limit of the normalized outputs, by continuity. Composing two protocols gives a protocol. Running two protocols side by side gives tensor closure. If a pure non-stabilizer $\psi$ lay in $\mathcal T^\rho$, then for every $\delta>0$ some convex combination of outputs would have fidelity at least $1-\delta$ with $\psi$. Fidelity with a pure state is linear, so a single output would too, and $\rho$ would be distillable. Hence $\mathcal T^\rho$ is a trap. Any trap containing $\rho$ contains $\mathcal T^\rho$, since it contains $\rho$ and the stabilizer states and is closed under the operations that generate $\mathcal T^\rho$. Every undistillable state lies in its own trap $\mathcal T^\rho$, and every state in a trap is undistillable, so $\cU$ is the union of all traps.

\emph{The equivalences.} Let $\rho,\rho'\in\cU$ and $x=\tfrac12(\rho\otimes\proj0+\rho'\otimes\proj1)$, where we pad $\rho$ and $\rho'$ with stabilizer ancillas to the same number of qudits and add one qudit as a flag. Firstly, $x$ is distillable if and only if $\rho\otimes\rho'$ is. Indeed, since the flags are classical, a branch of a protocol on $x^{\otimes N}$ outputs a convex combination of branches of protocols on $\rho^{\otimes a}\otimes\rho'^{\otimes b}$. Since fidelity with a pure state is linear, if the combination has fidelity at least $1-\delta$ with a target, so does one of these branches, and padding to $\max(a,b)$ copies of each gives a protocol on copies of $\rho\otimes\rho'$. Conversely, postselecting the flags of $x\otimes x$ on $(0,1)$ prepares $\rho\otimes\rho'$. Secondly, if $\cU$ is convex then $x\in\cU$, so $\rho\otimes\rho'\in\cU$ by the first point, and $\cU$ is closed under tensor products. Thirdly, if $\cU$ is closed under tensor products then $\rho\otimes\rho'\in\cU$, hence $x\in\cU$ by the first point, and discarding the flag shows that $\tfrac12(\rho+\rho')\in\cU$; the same argument works for every weight, so $\cU$ is convex. The last condition of the lemma restates closure under tensor products.

For two traps $\mathcal T,\mathcal T'$, neither of which contains the other, the first equivalence in the proof of \cref{lem:union} leaves exactly two possibilities. For $\rho\in\mathcal T\setminus\mathcal T'$ and $\rho'\in\mathcal T'\setminus\mathcal T$, either the flagged mixture $\tfrac12(\rho\otimes\proj0+\rho'\otimes\proj1)$ is undistillable, and then it lies in neither trap, or $\rho\otimes\rho'$ is distillable, and then $\cU$ is not convex. For $\mathcal T'=\cW$ and any trap $\mathcal T$ that contains a Wigner-negative state $\rho$, the second possibility occurs: by \cref{thm:universal}, $\rho\otimes\sigma$ is distillable for a suitable Wigner-positive $\sigma$.

\begin{corollary}\label{cor:nonconvex}
(a) Let $d$ be an odd prime, let $\rho\in\cC_n$ be a Wigner-negative state on $n$ qudits, which exists for every $n$ (\cref{lem:dip}), and let $\sigma$ be the tensor product of the normalized Choi states of $\mathcal N$, $\mathcal M_1$, $\mathcal M_2$ and $\Ou_\tau$ (\cref{lem:twoport}) for a pure non-stabilizer target $\tau$ on one qudit. Then $\rho\otimes\sigma$ is distillable, although $\rho$ and the Wigner-positive state $\sigma$ are undistillable. Hence, for every odd prime $d$, $\cU$ is neither closed under tensor products nor convex.
(b) For qutrits the same holds with single-qutrit ancillas: with $\sigma=h_0\otimes h_1\otimes h_2\in\cW$ at $s=1/480000$, the state $\rs\otimes\sigma$ is distillable. The activated state lives on $4$ qutrits, and so does the flagged mixture of \cref{lem:union} that witnesses non-convexity ($\rs$ padded with stabilizer ancillas to $3$ qutrits, plus a flag).
\end{corollary}

\begin{proof}
(a) The protocol of \cref{thm:universal}, with the transducer aimed at $\tau$, distills $\tau$ from copies of $\rho\otimes\sigma$, discarding the copies of $\rho$ and of the ancillas that it does not use. (b) Since $\min W_{\rs}=-1/15$, the proof of \cref{prop:activation} applies with $s=\min\{1/2100,(1/15)/32000\}=1/480000$ and distills the Strange state from copies of $\rs\otimes\sigma$. In both cases the rest is \cref{lem:union}.
\end{proof}

\Cref{thm:universal} also shows that $\cW$ cannot be enlarged.

\begin{corollary}\label{cor:maximal}
For every odd prime $d$, the Wigner-positive states form a maximal trap.
\end{corollary}

\begin{proof}
A trap strictly containing $\cW$ would contain a Wigner-negative state together with all Wigner-positive states, hence the ancillas of \cref{thm:universal}. It would then contain states arbitrarily close in fidelity to a pure non-stabilizer state. Since a trap is closed, it would contain that pure state, which no trap contains.
\end{proof}

After the first round, the states of the protocol of \cref{prop:activation} are Wigner-negative and have Strange fidelity above $3/5$, so the activation of \cref{cor:nonconvex}(b) passes through states outside both traps $\cW$ and $\cC_1$ (\cref{lem:strangebound}).

\section{The two-copy trap, with proofs}\label[supsec]{sup:twocopy}

The consequences for bound magic drawn in \cref{sup:traps} rest on the trap $\cC$ of de Silva and Zurel~\cite{dSZ}, a recent preprint. We prove here the four facts that we use: $\cC$ is a trap (\cref{lem:closure,lem:nopure}), it contains Wigner-negative states in every odd prime dimension and for every number of qudits (\cref{lem:dip}), and for qutrits it contains $\rs$ and keeps the Strange fidelity at most $3/5$ (\cref{lem:strangebound}). The test, the trap and the bound $3/5$ are theirs; \cref{lem:nopure}(a) is~\cite[Lemma~3.9]{dSZ}, and the bound of \cref{lem:strangebound} appears in~\cite[Cor.~4.2]{dSZ}. We give our own proof of closure. One computation shows that the beam splitter $B$ turns two copies of a stabilizer operation into a stabilizer operation on each output port. The positivity required by the test therefore survives every step of a protocol, exactly as Wigner positivity does. We use only $\Tr A_u=1$, $\Tr(A_uA_v)=D\,\delta_{uv}$, $\sum_uA_u=D\,\Id$, $A_u\preceq\Id$, and the action of Clifford unitaries on phase points: they act by affine symplectic maps, and a Clifford unitary, unique up to phase, implements each such map~\cite{Gross}.

Let $g(z,x)=(2z,x)$ on $\mathbb Z_d^{2n}$. The map $g$ multiplies the symplectic form $[u,u']=z\cdot x'-z'\cdot x$ by $2$. Write $\Omega_\rho=B(\rho\otimes\rho)B^\dagger$. The test of \cref{sup:traps} asks that $M_y(\rho)=D^{-1}\Tr_2[(\Id\otimes A_y)\Omega_\rho]\succeq0$ for every $y$, and $\Omega_\rho=\sum_yM_y(\rho)\otimes A_y$; a state $\rho$ \emph{passes} if $M_y(\rho)\succeq0$ for every $y$. We use the same definitions for operators $\rho\succeq0$ that are not normalized.

\begin{lemma}[Beam splitter]\label{lem:bs}
For all phase points $a,b$ of $n$ qudits,
\[
B(A_a\otimes A_b)B^\dagger=A_p\otimes A_q,\qquad B(T_a\otimes T_b)B^\dagger=T_p\otimes T_q,\qquad p=g\bigl(\tfrac{a+b}2\bigr),\quad q=g\bigl(\tfrac{a-b}2\bigr).
\]
Consequently:
\begin{enumerate}[label=(\roman*),leftmargin=*,itemsep=1pt]
\item $M_y(\rho)=\sum_uW_\rho(u+v)\,W_\rho(u-v)\,A_{g(u)}$, where $v$ is the phase point with $g(v)=y$;
\item if $C$ is a Clifford unitary with $CA_uC^\dagger=A_{Fu+c}$, then $B(C\otimes C)B^\dagger=C_1\otimes C_2$ for Clifford unitaries $C_1,C_2$ with $C_1A_pC_1^\dagger=A_{F'p+g(c)}$ and $C_2A_qC_2^\dagger=A_{F'q}$, where $F'=gFg^{-1}$;
\item $B$ acts qudit by qudit and fixes $\ket{0,0}$.
\end{enumerate}
\end{lemma}

\begin{proof}
On each qudit, $B$ permutes basis states by the linear map $L(j,k)=\bigl(\tfrac{j+k}2,\tfrac{j-k}2\bigr)$. A permutation $\ket{\mathbf j}\mapsto\ket{L\mathbf j}$ conjugates $X^{\mathbf x}$ to $X^{L\mathbf x}$ and $Z^{\mathbf z}$ to $Z^{L^{-\mathsf T}\mathbf z}$, and here $L^{-\mathsf T}=L^{-1}$ maps $(z_1,z_2)$ to $(z_1+z_2,z_1-z_2)$. So the $z$-components of $(a,b)$ go to those of $(p,q)$, and the $x$-components to $\bigl(\tfrac{x_1+x_2}2,\tfrac{x_1-x_2}2\bigr)$, which are those of $(p,q)$. The phase $\omega^{\mathbf z\cdot\mathbf x/2}$ in $T$ is preserved, since $(L^{-\mathsf T}\mathbf z)\cdot(L\mathbf x)=\mathbf z\cdot\mathbf x$, and $B$ commutes with $A_0\otimes A_0$, the permutation $\mathbf j\mapsto-\mathbf j$. This gives both formulas. (i) Expand $\Omega_\rho=\sum_{a,b}W_\rho(a)W_\rho(b)\,A_p\otimes A_q$. The trace against $A_y$ keeps the terms with $q=y$, that is $a-b=2v$; writing $a=u+v$ and $b=u-v$ gives $p=g(u)$. (ii) $C\otimes C$ moves $(a,b)$ to $(Fa+c,Fb+c)$, hence $(p,q)$ to $(F'p+g(c),F'q)$. Since $g$ multiplies the symplectic form by $2$, $F'$ is symplectic, so Clifford unitaries implement both maps. Unitaries that act alike on every $A_v$ agree up to a phase. (iii) $L$ fixes $(0,0)$.
\end{proof}

Recall that a linear map $\mathcal E$ is Wigner-positive if $\mathcal E(A_v)=\sum_wK(w|v)A_w$ with every $K(w|v)\ge0$. For a fixed record of outcomes and random choices, a branch of a stabilizer protocol is a composition of four elementary operations. These are a Clifford unitary, appending a qudit in $\ket0$, projecting a qudit onto $\ket0$, and discarding a qudit. Each is Wigner-positive. A Clifford unitary permutes the phase-point operators, appending uses $\proj0=d^{-1}\sum_zA_{(z,0)}$, projecting maps $A_{(z,x)}$ to $[x=0]\proj0$ on that qudit, and discarding uses $\Tr A_v=1$. Every branch has this form, since a stabilizer ancilla is $\ket0$ followed by a Clifford, and each outcome of a Pauli measurement is a Clifford, a projection onto $\ket0$ and a Clifford~\cite{VFGE}.

\begin{lemma}[Closure]\label{lem:closure}
\begin{enumerate}[label=(\alph*),leftmargin=*,itemsep=1pt]
\item $\proj0$ passes, and if $\alpha$ and $\beta$ pass, so does $\alpha\otimes\beta$, with $M_{(u,u')}(\alpha\otimes\beta)=M_u(\alpha)\otimes M_{u'}(\beta)$.
\item If $\rho$ passes, so does the unnormalized output $\mathcal E(\rho)$ of every branch $\mathcal E$ of a stabilizer protocol.
\item The convex hulls $\cC_n$ of the passing $n$-qudit states are compact, contain the stabilizer states, satisfy $\cC_n\otimes\cC_m\subseteq\cC_{n+m}$, and contain every normalized conditional output, of positive probability, of a stabilizer protocol applied to states of $\cC$.
\end{enumerate}
\end{lemma}

\begin{proof}
(a) By \cref{lem:bs}(iii), $\Omega_{\proj0}=\proj0\otimes\proj0$, so $M_y(\proj0)=W_{\proj0}(y)\proj0\succeq0$. Since $B$ acts qudit by qudit, $\Omega_{\alpha\otimes\beta}$ is $\Omega_\alpha\otimes\Omega_\beta$ after regrouping registers, which gives the product rule. (b) Apply an elementary operation $\mathcal E$ to both copies. By \cref{lem:bs}(ii) and (iii), $\Omega_{\mathcal E(\rho)}=(\mathcal E_1\otimes\mathcal E_2)(\Omega_\rho)$, where $\mathcal E_1$ is completely positive and $\mathcal E_2$ is an elementary operation on the second port: a Clifford for a Clifford, and the same operation on the same qudit for the other three, because $B$ fixes $\ket{0,0}$ and acts qudit by qudit. With $\mathcal E_2(A_v)=\sum_wK_2(w|v)A_w$,
\[
M_w\bigl(\mathcal E(\rho)\bigr)=\sum_vK_2(w|v)\,\mathcal E_1\bigl(M_v(\rho)\bigr)\succeq0 ,
\]
and a branch is a composition of elementary operations. Since $\Omega_{c\rho}=c^2\Omega_\rho$, normalization plays no role. (c) The passing states form a closed and bounded set, so their convex hull is compact. The state $\ket{0\cdots0}$ passes by (a), and so does every stabilizer state $C\ket{0\cdots0}$, by (b). Tensor products of states of $\cC$ are mixtures of products of passing states, which pass by (a). A normalized conditional output is the normalized sum, over the compatible outcome records and random choices, of branches applied to such products; by (b) each term passes, so the output is a convex combination of normalized passing states.
\end{proof}

\begin{lemma}[No pure magic in $\cC$]\label{lem:nopure}
For a pure $n$-qudit state $\psi$ let $\gamma_\psi=\Tr_2\bigl[B\proj{\psi\psi}B^\dagger\bigr]$.
\begin{enumerate}[label=(\alph*),leftmargin=*,itemsep=1pt]
\item $\bra\psi\tau\ket\psi\le\sqrt{\lambda_{\max}(\gamma_\psi)}$ for every $\tau\in\cC_n$.
\item If $\lambda_{\max}(\gamma_\psi)=1$, then $\psi$ is a stabilizer state.
\end{enumerate}
Hence $\cC_n$ contains no pure non-stabilizer state, $\cC$ is a trap, and every state of $\cC$ is undistillable.
\end{lemma}

\begin{proof}
(a) Let $\tau$ pass. Since $M_y(\tau)\succeq0$ and $A_y\preceq\Id$, $\Omega_\tau=\sum_yM_y(\tau)\otimes A_y\preceq\bigl(\sum_yM_y(\tau)\bigr)\otimes\Id=\Tr_2(\Omega_\tau)\otimes\Id$. With $\ket\Psi=B\ket{\psi\psi}$,
\[
\bra\psi\tau\ket\psi^2=\bra\Psi\Omega_\tau\ket\Psi\le\Tr\bigl[\gamma_\psi\,\Tr_2(\Omega_\tau)\bigr]\le\lambda_{\max}(\gamma_\psi),
\]
because $\Tr_2(\Omega_\tau)$ is a state. Since $\bra\psi\tau\ket\psi$ is linear in $\tau$, the bound extends to the convex hull $\cC_n$. (b) If $\gamma_\psi$ is pure, then $\ket\Psi=\ket{\phi_1}\ket{\phi_2}$. Let $\chi(u)=\bra\psi T_u\ket\psi$, so that $|\chi(u)|\le1$ and $\sum_u|\chi(u)|^2=D$, since the $T_u/\sqrt D$ form an orthonormal basis of operators. By \cref{lem:bs}, $\chi(a)\chi(b)=\bra{\phi_1}T_p\ket{\phi_1}\bra{\phi_2}T_q\ket{\phi_2}$. For $a=b=u$ this becomes $\chi(u)^2=\bra{\phi_1}T_{g(u)}\ket{\phi_1}$, and since $g$ is a bijection and $\phi_1$ is pure,
\[
D=\sum_u\bigl|\bra{\phi_1}T_{g(u)}\ket{\phi_1}\bigr|^2=\sum_u|\chi(u)|^4\le\sum_u|\chi(u)|^2=D .
\]
Equality forces $|\chi(u)|\in\{0,1\}$ for every $u$, so $\psi$ is an eigenvector of exactly $D$ Weyl operators. Two Weyl operators with a common eigenvector commute, and products of Weyl operators are Weyl operators up to phase, so these $D$ operators form a maximal commuting set, and $\psi$ is their stabilizer state~\cite{Gross}. For the last claims, a pure $\psi\in\cC_n$ has $\lambda_{\max}(\gamma_\psi)=1$ by (a), and with \cref{lem:closure} the family $\cC$ satisfies every condition of a trap.
\end{proof}

\begin{lemma}[Bound magic in $\cC$]\label{lem:dip}
Let $d$ be an odd prime, let $\sigma$ be a qudit state with $W_\sigma(v)=\alpha+\gamma\,[v=0]$ for some $\alpha>0$, and put $x=-\gamma/\alpha$. If $1<x\le3/2$, then $\sigma$ is Wigner-negative and passes. Such states exist: $\sigma=\alpha d\,\Id+\gamma A_0$ with $\alpha=1/(d^2-x)$ has eigenvalues $\alpha(d\pm x)>0$. Hence, for every odd prime $d$ and every $n$, $\sigma\otimes\proj0^{\otimes(n-1)}$ is a Wigner-negative state of $\cC_n$. For $d=3$, $\rs=(2\Id-A_0)/5$ has $\alpha=2/15$ and $x=3/2$, so $\rs$ and every $\rho_\epsilon$ with $3/5\le\epsilon\le1$ lie in $\cC_1$.
\end{lemma}

\begin{proof}
First, $W_\sigma(0)=\alpha(1-x)<0$. We evaluate \cref{lem:bs}(i), using $\sum_mA_m=d\,\Id$: for $y\ne0$ the products $W_\sigma(u+v)W_\sigma(u-v)$ equal $\alpha^2$ except at the two distinct points $u=\pm v$, where they equal $\alpha(\alpha+\gamma)$. Hence
\[
M_y(\sigma)=\alpha^2d\,\Id-x\alpha^2\bigl(A_{g(v)}+A_{-g(v)}\bigr)\succeq\alpha^2(d-2x)\,\Id\succeq0,
\]
since $A_u\preceq\Id$ and $2x\le3\le d$. For $y=0$, only $u=0$ differs, and $M_0(\sigma)=\alpha^2\bigl(d\,\Id+(x^2-2x)A_0\bigr)\succeq0$, since $|x^2-2x|\le1$ for $1\le x\le2$ and $A_0$ has eigenvalues $\pm1$. The tensor product passes by \cref{lem:closure}(a). For $d=3$, $\rho_\epsilon$ with $3/5\le\epsilon\le1$ is a mixture of $\rs=\rho_{3/5}$ and of the stabilizer mixture $\Id/3$, both in the convex set $\cC_1$.
\end{proof}

\begin{lemma}[Strange fidelity]\label{lem:strangebound}
For $d=3$, $\bra S\tau\ket S\le3/5$ for every $\tau\in\cC_1$, with equality at $\rs$.
\end{lemma}

\begin{proof}
Let $\tau$ pass, write $\tau_{jk}=\bra j\tau\ket k$ and $e=(1,0)$, that is $z=1$ and $x=0$. Since $B^\dagger\ket{0,m}=\ket{m,-m}$ and $A_e\ket j=\omega^{j}\ket{-j}$,
\[
3\bra0M_e(\tau)\ket0=\Tr\bigl[(\proj0\otimes A_e)\,\Omega_\tau\bigr]=\sum_m\omega^m\,\tau_{m,-m}\,\tau_{-m,m}=\tau_{00}^2-|\tau_{12}|^2 .
\]
As $M_e(\tau)\succeq0$, $\tau_{00}\ge|\tau_{12}|$, and therefore $\bra S\tau\ket S=\tfrac12(1-\tau_{00})-\mathrm{Re}\,\tau_{12}\le\tfrac12(1+\tau_{00})$. Each of the $24$ Cliffords $U$ whose phase-space map fixes the origin commutes with $A_0=\Id-2\proj S$, so it fixes $\ket S$ up to phase, and $U\tau U^\dagger$ passes by \cref{lem:closure}(b). Hence $f=\bra S\tau\ket S\le\tfrac12\bigl(1+\bra0U\tau U^\dagger\ket0\bigr)$ for each $U$. These Cliffords act irreducibly on the complement of $\ket S$, which contains $\ket0$, so the average of $U^\dagger\proj0U$ is $(\Id-\proj S)/2$, and the average of $\bra0U\tau U^\dagger\ket0$ is $(1-f)/2$. Averaging gives $f\le\tfrac12\bigl(1+\tfrac{1-f}2\bigr)$, that is $f\le3/5$, and the bound extends to $\cC_1$ by linearity. Finally $\bra S\rs\ket S=\tfrac25+\tfrac15=\tfrac35$.
\end{proof}

\section{Limits on activation and distillation}\label[supsec]{sup:rates}

In this section a \emph{noncontextual operation} is a completely positive, trace-nonincreasing map with nonnegative Wigner kernel, between any numbers of qudits. By \cref{lem:teleport} this class contains stabilizer operations with Wigner-positive ancillas of any size, postselection included, so every bound below holds for ancillas of any size. Let $\cK$ be the cone of Hermitian operators $X$ with $W_X\ge0$, and write $X\le Y$ when $Y-X$ is positive semidefinite. We use three facts throughout. Firstly, a noncontextual operation $\Phi$ preserves $\le$, and it maps $\cK$ into $\cK$, since $W_{\Phi(X)}(y)=\sum_uK(y|u)W_X(u)$ holds for every Hermitian $X$ by linearity. Its adjoint $\Phi^\dagger$ is completely positive and also maps $\cK$ into $\cK$, since $\Tr(A_u\Phi^\dagger(Y))=\Tr(\Phi(A_u)Y)$ and $\Tr(XY)=D\sum_vW_X(v)W_Y(v)$. Secondly, $\cK$ is closed under tensor products, since the phase-point operators of a composite system are products. Thirdly, $\Tr(XY)\ge0$ for $X,Y\in\cK$, by the same formula.

For a state $\rho$ let
\begin{align*}
e^{H(\rho)}&=\inf\{\lambda:\ \xi\in\cK,\ \rho\le\xi\le\lambda\rho\},\\
e^{L'(\rho)}&=\inf\{\lambda:\ a,b\in\cK,\ a+b\ge0,\ \rho\le a-b,\ a+b\le\lambda\rho\},\\
e^{L(\rho)}&=\sup\Bigl\{\frac{\Tr(E_-\rho)}{\Tr(E_+\rho)}:\ E_\pm\ge0,\ E_+\pm E_-\in\cK,\ \Tr(E_+\rho)>0\Bigr\},
\end{align*}
with values in $[0,\infty]$. The operator $\xi$ in the first line is positive semidefinite, since $\xi\ge\rho$. So $e^{H}$ is the projective robustness of~\cite{Regula} with respect to the Wigner-positive states, and $H(\rho)=\min_\xi d_{\mathrm H}(\rho,\xi)$ over Wigner-positive $\xi$, where $d_{\mathrm H}(X,Y)=\ln\bigl(\min\{\mu:X\le\mu Y\}\min\{\mu:Y\le\mu X\}\bigr)$ is Hilbert's projective metric on the positive semidefinite cone~\cite{RKW}. We call a pair $(E_-,E_+)$ as in the last line a \emph{test}. The monotone of the main text is $H$. The quantities $L'$ and $L$ are auxiliary: $L'$ relaxes the condition defining $H$, and $L$ is built from tests that a noncontextual operation can pull back, which makes it superadditive. That projective robustness does not increase under probabilistic noncontextual operations is an instance of a general theorem of Regula~\cite{Regula}; we include the short proof for completeness.

\begin{proposition}[Monotones]\label{prop:monotones}
\begin{enumerate}[label=(\alph*),leftmargin=*,itemsep=2pt]
\item $L\le L'\le H$.
\item For every phase point $u$, $L(\rho)\ge2\operatorname{artanh}\nu_u$ with $\nu_u=-\Tr(A_u\rho)=-D\,W_\rho(u)$. Hence $L$, $L'$ and $H$ vanish on the Wigner-positive states and are positive on every Wigner-negative state.
\item The three quantities do not increase under noncontextual operations, postselection included: for every noncontextual $\Phi$ with $\Phi(\rho)\ne0$ and for $Q=L,L',H$, one has $Q(\Phi(\rho)/\Tr\Phi(\rho))\le Q(\rho)$.
\item $L'$ and $H$ are subadditive on tensor products, and $L$ is superadditive: $L(\rho\otimes\sigma)\ge L(\rho)+L(\sigma)$.
\item On the parity line of $n$ qudits about any point $u$, $\rho_\alpha=\alpha P_-/m_-+(1-\alpha)P_+/m_+$ with $P_\pm=(\Id\pm A_u)/2$ of ranks $m_\pm=(D\pm1)/2$, one has $L=L'=H=\ln\frac\alpha{1-\alpha}=2\theta$ for $\alpha\ge1/2$, where $\nu=2\alpha-1=\tanh\theta$.
\end{enumerate}
\end{proposition}

\begin{proof}
(a) Taking $a=\xi$ and $b=0$ shows $L'\le H$. For a test and a feasible pair $(a,b)$ of $L'$ with value $\lambda$,
\[
\Tr(E_-\rho)\le\Tr\bigl(E_-(a-b)\bigr)\le\Tr\bigl(E_+(a+b)\bigr)\le\lambda\Tr(E_+\rho),
\]
where the middle inequality is $\Tr\bigl((E_+-E_-)a\bigr)+\Tr\bigl((E_++E_-)b\bigr)\ge0$, by the third fact. (b) The test $E_\pm=P_\pm=(\Id\pm A_u)/2$ is admissible, since $E_++E_-=\Id$ and $E_+-E_-=A_u$ lie in $\cK$, and it gives the ratio $(1+\nu_u)/(1-\nu_u)$. If $\rho$ is Wigner-positive, $\xi=\rho$ gives $H(\rho)=0$, and the test $E_\pm=\Id$ gives $L\ge0$, so (a) gives $L=L'=H=0$. (c) If $\rho\le\xi\le\lambda\rho$ with $\xi\in\cK$, then $\Phi(\rho)\le\Phi(\xi)\le\lambda\Phi(\rho)$ with $\Phi(\xi)\in\cK$, and the same argument, applied to $a$ and $b$, gives the claim for $L'$. For $L$, a test $(E_-,E_+)$ for $\Phi(\rho)$ pulls back to the test $(\Phi^\dagger(E_-),\Phi^\dagger(E_+))$ for $\rho$ with the same ratio. All three quantities are invariant under rescaling $\rho$, so normalization does not matter. (d) For $H$, take $\xi\otimes\xi'$: one has $\xi\otimes\xi'-\rho\otimes\rho'=(\xi-\rho)\otimes\xi'+\rho\otimes(\xi'-\rho')\ge0$, and similarly for the upper bound. For $L'$, given pairs $(a,b)$ and $(a',b')$, the pair $(a\otimes a'+b\otimes b',\ a\otimes b'+b\otimes a')$ lies in $\cK$, has difference $(a-b)\otimes(a'-b')$ and sum $(a+b)\otimes(a'+b')$, and the same two estimates apply; the second uses $a+b\ge0$. For $L$, given tests $(E_-,E_+)$ and $(E'_-,E'_+)$, the pair $(E_-\otimes E'_-,\ E_+\otimes E'_+)$ is a test, since
\[
E_+\otimes E'_+\pm E_-\otimes E'_-=\tfrac12\bigl[(E_++E_-)\otimes(E'_+\pm E'_-)+(E_+-E_-)\otimes(E'_+\mp E'_-)\bigr]\in\cK,
\]
and its ratio is the product of the two ratios. (e) The test $(P_-,P_+)$ gives $L\ge\ln\frac\alpha{1-\alpha}$. Conversely $\xi=\alpha(P_-/m_-+P_+/m_+)$ satisfies $\rho_\alpha\le\xi\le\frac\alpha{1-\alpha}\rho_\alpha$, and $\xi\in\cK$, since $\Tr(A_vP_\pm)=\tfrac12$ for $v\ne u$ and $\Tr(A_u\xi)=\alpha(-1+1)=0$. With (a) this gives equality.
\end{proof}

\begin{corollary}[Limits on amplification]\label{cor:limits}
Let a noncontextual operation map $c$ copies of $\rho$, together with any Wigner-positive ancillas, to a branch whose output, after the twirl over the Cliffords that fix the origin, is the parity-line state with $\nu'=\tanh\theta'\ge0$. Then $2\theta'\le c\,L'(\rho)\le c\,H(\rho)$. In particular a round on $c$ copies of parity-line states has $\theta'\le c\theta$ and slope at most $c$ at $\nu=0$, and on the Strange line, where $H(\rho_\epsilon)=\ln\frac{3-2\epsilon}{2\epsilon}$, reaching $\nu'$ requires $c\ge2\operatorname{artanh}(\nu')/H(\rho_\epsilon)$.
\end{corollary}

\begin{proof}
By \cref{prop:monotones}(c)--(e), $2\theta'=L'(\rho_{\alpha'})\le L'(\rho^{\otimes c}\otimes\sigma)\le c\,L'(\rho)+L'(\sigma)=c\,L'(\rho)$, since the twirl is a noncontextual operation and $L'(\sigma)=0$ for Wigner-positive $\sigma$. On the parity line $L'=2\theta$, so $\operatorname{artanh}\nu'\le c\operatorname{artanh}\nu$, whose slope at $\nu=0$ is $c$. The Strange line is the parity line with $\alpha=1-2\epsilon/3$.
\end{proof}

The Strange line is one instance of a general fact: mixing any contextual state with noise drives $H$ to zero at the noncontextual boundary, so the number of copies diverges there.

\begin{corollary}[Noisy states]\label{cor:noisy}
Let $\rho$ be a Wigner-negative state of $n$ qudits, $D=d^n$, let $\rho_p=(1-p)\rho+p\,\Id/D$, and let $p^\ast$ be the least $p$ for which $\rho_p$ is Wigner-positive. Then $0<p^\ast<1$, and for $p^\ast/2\le p<p^\ast$
\[
H(\rho_p)\le\frac{(D+2)(p^\ast-p)}{p^\ast}.
\]
Hence a noncontextual operation that turns $c$ copies of $\rho_p$, together with any Wigner-positive ancillas, into a parity-line state with violation $\nu'$ needs $c\ge2p^\ast\operatorname{artanh}(\nu')/\bigl((D+2)(p^\ast-p)\bigr)$, which diverges as $p\to p^\ast$.
\end{corollary}

\begin{proof}
Since $W_{\rho_p}=(1-p)W_\rho+p/D^2$ is affine in $p$, negative at $p=0$ and positive at $p=1$, the least $p^\ast$ exists and lies in $(0,1)$. Put $\sigma=\rho_{p^\ast}$, which is Wigner-positive, and $\delta=p^\ast-p$. Then $\rho_p-\sigma=\delta(\rho-\Id/D)\le\delta\,\Id$, and $\sigma\ge(p^\ast/D)\Id$, so $\rho_p\le(1+\delta D/p^\ast)\sigma$. Likewise $\sigma-\rho_p=\delta(\Id/D-\rho)\le(\delta/D)\Id$ and $\rho_p\ge(p/D)\Id$, so $\sigma\le(1+\delta/p)\rho_p$. The Wigner-positive operator $\xi=(1+\delta D/p^\ast)\sigma$ therefore satisfies $\rho_p\le\xi\le\lambda\rho_p$ with $\lambda=(1+\delta D/p^\ast)(1+\delta/p)$, and $H(\rho_p)\le\ln\lambda\le\delta D/p^\ast+\delta/p\le\delta(D+2)/p^\ast$, using $p\ge p^\ast/2$. The bound on $c$ is \cref{cor:limits}.
\end{proof}

For the protocols of the main text, \cref{cor:limits} compares as follows. The amplifier of \cref{lem:twoport} has slope $(d+1)/d$ against the bound $2$, and the round of \cref{prop:activation} has slope $512/455$ against the bound $4$.

The bounds above concern a single branch. The success probabilities, which set the polynomial degree in \cref{rem:cost2}, do not affect projective quantities. On the Strange line a separate argument bounds copies and success probability together.

\begin{proposition}[Copies and success probability]\label{prop:acceptance}
Let $\Phi$ be a noncontextual operation from $N$ qutrits to one qutrit, and let $\rho_\alpha$ be a parity-line state with violation $\nu=2\alpha-1>0$. If $\Phi$ succeeds on $\rho_\alpha^{\otimes N}$ with probability $p=\Tr\Phi(\rho_\alpha^{\otimes N})>0$ and its normalized output has Strange fidelity $F>\tfrac12$, then
\[
\frac Np\ \ge\ \frac{(1-\nu^2)\ln\bigl(1+2(F-\tfrac12)^2\bigr)}{\nu^2}.
\]
\end{proposition}

\begin{proof}
Expand $\rho_\alpha^{\otimes N}=\sum_sP_\alpha(s)\,\pi_s$ over parity patterns $s\in\{-,+\}^N$, where $\pi_s$ is the product of the states $P_{s_i}/m_{s_i}$ and $P_\alpha$ is the law of $N$ independent signs that equal $-$ with probability $\alpha$. Then $\Phi(\rho_\alpha^{\otimes N})=\sum_sP_\alpha(s)\,\xi_s$ with $\xi_s=\Phi(\pi_s)\ge0$ and $t_s=\Tr\xi_s\le1$. Write $h_s=\bra S\xi_s\ket S-t_s/2$, so that $h_s^2\le t_s^2/4\le t_s/4$. At $\alpha=\tfrac12$ the input is Wigner-positive, so the output is too, and its Strange fidelity is at most $\tfrac12$, since $\bra S\sigma\ket S=(1-3W_\sigma(0))/2$ by $A_0=\Id-2\proj S$; hence $\sum_sP_{1/2}(s)h_s\le0$, while $\sum_sP_\alpha(s)h_s\ge(F-\tfrac12)p$ by assumption.

Write $\kappa_F=F-\tfrac12$ and $p_{1/2}=\sum_sP_{1/2}(s)t_s$. By the Cauchy--Schwarz inequality,
\[
\kappa_Fp\le\sum_s\bigl(P_\alpha(s)-P_{1/2}(s)\bigr)h_s\le\tfrac12\,c\,\sqrt{p_{1/2}},\qquad p_{1/2}-p=\sum_s\bigl(P_{1/2}(s)-P_\alpha(s)\bigr)t_s\le c'\sqrt p,
\]
where $c^2=\chi^2(P_\alpha\|P_{1/2})=(1+\nu^2)^N-1$ and $c'^2=\chi^2(P_{1/2}\|P_\alpha)=(1-\nu^2)^{-N}-1$, since both laws are products.

If $p\ge c'^2$, then $p_{1/2}\le2p$ and $p\le c^2/(2\kappa_F^2)$, so $N\ln(1+\nu^2)\ge\ln(1+2\kappa_F^2p)\ge p\ln(1+2\kappa_F^2)$, using $p\le1$. Otherwise $-N\ln(1-\nu^2)\ge\ln(1+p)\ge p\ln2$. Since $\ln(1+\nu^2)\le\nu^2\le-\ln(1-\nu^2)\le\nu^2/(1-\nu^2)$ and $\ln(1+2\kappa_F^2)\le\ln\tfrac32<\ln2$, both cases give the bound.
\end{proof}

So any protocol of noncontextual operations that outputs one Strange state per run needs a number of copies of order $\nu^{-2}$ near the facet.

By analogy with a network of passive components, the monotone $H$ behaves like a signal that lossy elements can attenuate and combiners can add, but that no noncontextual operation can create. We now make this precise.

Firstly, recall that $H(\rho)$ is the distance from $\rho$ to the nearest Wigner-positive state $\xi$ in Hilbert's projective metric $d_{\mathrm H}$. A noncontextual operation $\Phi$ maps $\xi$ to a Wigner-positive state, so $H(\Phi(\rho))\le d_{\mathrm H}(\Phi(\rho),\Phi(\xi))$. The Birkhoff--Hopf theorem bounds the right-hand side: every positive map $\Phi$ contracts Hilbert distances by the factor $\eta(\Phi)=\tanh(\Delta(\Phi)/4)\le1$, that is, $d_{\mathrm H}(\Phi(X),\Phi(Y))\le\eta(\Phi)\,d_{\mathrm H}(X,Y)$, where $\Delta(\Phi)$ is the largest Hilbert distance between two outputs of $\Phi$~\cite[Thm.~4]{RKW}. Hence
\[
H\bigl(\Phi(\rho)\bigr)\le\eta(\Phi)\,H(\rho).
\]
A map whose outputs all lie close together, in this sense, has a small $\eta$ and is a strong attenuator. For example, apply the twirl over the Cliffords that fix the origin and then, with probability $1-s$, replace the output by the facet state $\rho_{1/2}$. This noncontextual operation sends $\nu$ to $s\nu$. Its two most distant outputs have $\Tr(P_\mp X)=(1\pm s)/2$, at Hilbert distance $\Delta=2\ln\frac{1+s}{1-s}=4\operatorname{artanh}s$, so $\eta=s$: the map attenuates $H$ by exactly the factor by which it shrinks $\nu$ near the facet.

Secondly, $H$ is subadditive on tensor products (\cref{prop:monotones}(d)), so at a node that acts on several inputs at once the contributions of the inputs at most add. Consider a protocol drawn as a tree, with the copies of $\rho$ and the Wigner-positive ancillas at the leaves and a noncontextual operation at every node. Induction from the leaves to the root gives
\[
H(\text{root})\ \le\ \sum_{\text{leaves }\ell}\Bigl(\prod_{\text{nodes on the path from }\ell}\eta\Bigr)H(\rho_\ell).
\]
The ancillas have $H=0$, so their terms vanish. Each copy of $\rho$ contributes its own $H$, attenuated by every node on its way to the root. Therefore the root can reach $c\,H(\rho)$ from $c$ copies only if every node between a copy of $\rho$ and the root has $\eta=1$.

\end{document}